\documentclass[12pt]{article}
\usepackage{amsmath}%
\usepackage{amsfonts}%
\usepackage{amssymb}
\usepackage{graphicx}
\usepackage{bm}
\usepackage{braket}
\usepackage{amssymb}
\usepackage{mathtools}
\usepackage{float}
\usepackage{cite}
\usepackage{caption}
\usepackage[left=25mm,right=25mm,top=27mm,bottom=27mm]{geometry}
\usepackage[only,llbracket,rrbracket]{stmaryrd}
\usepackage[section]{placeins}
\usepackage[english]{babel}
\usepackage[Symbol]{upgreek}
\usepackage{color}
\usepackage{caption}
\usepackage[titletoc,toc,title]{appendix}
\usepackage{lineno,hyperref}
\usepackage{setspace}
\usepackage{tikz}
\usetikzlibrary{shapes.geometric, arrows.meta, positioning}
\usepackage{algorithm}
\usepackage{algorithmic}

\DeclarePairedDelimiter\abs{\lvert}{\rvert}%
\DeclareMathOperator{\sign}{sgn}

\begin{document}
\title{\centering {Contact in Strain Gradient Elasticity:} \\ \centering{The Rigid Flat Punch Problem}
}

\author{P.A. Gourgiotis$^1$\footnote{Corresponding author: Panos Gourgiotis Email: pgourgiotis@mail.ntua.gr}, $\>$  Th. Zisis$^1$, $\>$  A.E. Giannakopoulos$^1$, $\>$  H.G. Georgiadis$^{1,2}$\\
\\
\normalsize{${}^{1}$ Department of Mechanics, National Technical University of Athens,}\\
\normalsize{Zographou, GR-15773, Greece}\\
\normalsize{${}^{2}$ Office of Theoretical and Applied Mechanics,}\\
\normalsize{Academy of Athens, Greece}
}
\date{December 29, 2026}

\maketitle

\begin{abstract}
\noindent
This work revisits the classical flat-punch indentation problem within the framework of Mindlin’s form-II strain-gradient elasticity, uncovering new phenomena driven by the interplay between contact geometry and material length scale. The analysis is carried out under plane strain conditions, and the corresponding mixed boundary value problem is solved using integral equation techniques. Two distinct contact regimes are examined. In the first, assuming full contact beneath the rigid indenter, the pressure distribution exhibits hypersingular behavior with tensile (adhesive-like) tractions near the contact edges. These arise purely from kinematic constraints, without invoking any cohesive law or surface energy. The second regime emerges by relaxing the flatness assumption, allowing for partial separation beneath the punch. In this case, contact is sustained only within a central region, flanked by separation gaps near the edges and balanced by concentrated edge reactions. The resulting pressure is entirely positive and exhibits a classical square-root singularity. Both the contact width and edge forces are shown to depend sensitively on Poisson's ratio and the material length scale. Beyond a critical length, the contact region collapses, and the problem reduces to the superposition of two Flamant-type concentrated contact solutions. These findings reveal a rich class of indentation responses naturally captured by strain gradient elasticity—phenomena inaccessible to classical continuum models. They may have important implications for nano/micro-indentation experiments on materials with pronounced internal length scales, such as polymers, ceramics, composites, cellular solids, masonry, and biological tissues.
\end{abstract}

\noindent \emph{Keywords:} strain gradient elasticity, bilateral contact, unilateral contact, partial separation, microstructure effects

\section{Introduction}

Indentation testing is a fundamental technique for characterizing mechanical behavior at small scales, particularly in the context of nano- and micro-mechanics \cite{fischer2006critical}. A consistent observation across a wide range of such experiments is the emergence of size effects — responses that depend not only on the geometric scale of the test but also on intrinsic material microstructure. These deviations from classical elastic or plastic behavior are especially pronounced in metals and polymers, where the observed stiffness or hardness can vary significantly with indentation depth or indenter size.

In metals, size-dependent indentation responses are well understood and largely attributed to the accumulation of geometrically necessary dislocations \cite{nix1998indentation}. In contrast, polymers such as ultra-high molecular weight polyethylene, polytetrafluoroethylene (PTFE), PMMA, polycarbonate, epoxy, and silicone rubber also exhibit strong size effects even under purely elastic conditions \cite{Flores1998,Mcfar2005,Han2016}. For example, McFarland and Colton \cite{Mcfar2005} observed that samples of silicone rubber show up to fourfold increases in measured hardness at shallow indentation depths—behavior that cannot be explained within the framework of classical elasticity. These effects are generally attributed to the complex microstructural architecture and cross-link density of polymers, which operate at scales comparable to that of the indentation region. Similar trends have been reported in polymeric foams and cellular solids under bending and torsion, where the material response is dominated by the underlying void geometry and mesostructure \cite{Nikol07, Han2010}. A recent review on size-dependent effects in contact mechanics can be found in \cite{Li2025}.

To account for such scale-dependent phenomena, various advanced modeling approaches have
been proposed. Among them, generalized continuum theories offer a continuum-level framework
for capturing microstructural effects by enriching the material response with additional
deformation measures and internal length scales.  In particular, strain gradient elasticity (SGE) --- originally formulated by Toupin
\cite{Tou62} and Mindlin \cite{Min64} --- extends classical elasticity by including strain
gradients in the strain energy density while retaining a displacement-based kinematics. This introduces material length scales in the constitutive equations and
thereby enables the modeling of microstructure-sensitive elastic behavior within a
continuum description. Experimental evidence for higher-gradient effects in solids and
fluids (e.g., pantographic lattices, miniaturized beams, blood rheology) has been reviewed in \cite{muller2020experimental}.

Strain gradient elasticity has been applied in a variety of contexts. In fracture and
damage mechanics it has been used to regularize stress and strain fields
near defects and to model size effects in failure processes
\cite{gourgiotis2009plane, aravas2009plane, nguyen2019vibration, chirkov2024mixed,
solyaev2025enriched, yang2025surface, forest2016nonlinear}. In wave propagation problems,
SGE provides a natural framework for describing dispersion at high frequencies and
microstructure-driven changes in dynamic stiffness
\cite{georgiadis2004dispersive, gourgiotis2013reflection, rosi2016anisotropic,
gourgiotis2015torsional, li2015reflection, gortsas2023strain, zisis2023wave,
mawassy2023effect, delfani2024strain, wongviboonsin2025size}. More recently,
gradient-type elastic formulations have also been employed in the mechanical analysis of
architected materials and metamaterials \cite{bacca2013mindlin, rahali2022second, yang2022verification, yang2023effective}, where the internal length scales of the continuum model can be related
to the characteristic cell size of the underlying microstructure.

In addition, strain-gradient formulations have been widely used in the micromechanics of
inhomogeneities and defects, including Eshelby-type inclusion problems, dislocations, stress
concentrations and composite microstructures \cite{lazar2007eshelby, gao2010strain, gao2010solution, gortsas2018strain, delfani2019effective, xie2025kirsch}. In these settings, strain-gradient models are employed to describe the
local fields around inhomogeneities and to extract effective properties of heterogeneous
materials. Closely related gradient-enhanced models have also been developed for coupled
electromechanical phenomena, such as flexoelectricity, where strain gradients contribute
directly to polarization and size-dependent responses \cite{giannakopoulos2023hyperbolicity, xie2024ellipsoidal}.

While numerous contact problems have been studied within the frameworks of couple-stress
and micropolar elasticity (e.g.~\cite{Zis14, KarBha17, Song17, Wang18, gourgzisis2019,
Stup20, zisis2022cylindrical}), and more recently in couple-stress-based models of
flexoelectric solids \cite{xie2025plane}, analytical and computational studies in
strain-gradient elasticity remain scarce. This scarcity reflects both the mathematical
complexity of the higher-order field equations and boundary conditions and the increased
computational cost associated with resolving the resulting boundary layers. In the
context of simplified strain-gradient elasticity, Gao and Zhou~\cite{gao2013strain}
analysed half-space and half-plane problems subjected to prescribed Hertz-type surface
tractions, thereby computing the associated displacement and stress fields. Such
problems, however, differ fundamentally from the mixed boundary-value nature of contact,
in which the pressure distribution must be solved as part of the formulation rather than
imposed a priori. More recently, strain-gradient-based contact formulations have also
been considered in axisymmetric settings. In particular, Yuan et al.~\cite{Yuan2025}
analyzed the Hertzian indentation of a strain-gradient half-space using a one-length
Mindlin-type bulk model combined with surface elasticity, and derived singular integral
equations for the pressure and contact radius, which were solved numerically. Because
the indenter considered in~\cite{Yuan2025} is smooth the resulting contact
remains purely compressive and no tensile edge zones or separation arise in that
setting.

In the present work we instead consider the two-dimensional flat punch indentation
problem on a half-plane within the framework of strain gradient elasticity. In contrast to
the smooth Hertzian case, the presence of sharp corners under the flat punch leads to
qualitatively different edge behavior. Two distinct regimes are uncovered. In the first,
assuming full contact beneath the indenter, the contact pressure exhibits hypersingular
and tensile behavior near the edges — an outcome of purely geometric constraints. This
response, though lacking any explicit surface energy model, can be interpreted as
mimicking adhesive behavior. In the second regime, the flatness constraint is relaxed,
allowing edge detachment. The solution now consists of a central contact region, flanked
by separation gaps and supported by concentrated reactions at the corners of the indenter.
As the ratio $\ell/a$ (material length scale to indenter half-width) increases, the
central contact zone narrows and eventually disappears beyond a critical threshold,
reducing the solution to two isolated point contacts. This transition is naturally
captured by strain gradient elasticity and has no analogue in classical or couple-stress
theories.

Further support for the role of gradients and internal length scales in interfacial mechanics comes from atomistic simulations and continuum models of layered systems. For example, molecular dynamics simulations of nano-asperity pull-off reveal detachment forces that deviate from classical JKR or DMT predictions due to localized edge effects \cite{luan2005breakdown}. Similarly, strain gradient formulations applied to bonded layered composites predict enhanced edge stresses within thin adhesive interfaces, even in the absence of cohesive laws \cite{serpilli2024hard}. Comparable effects have also been reported in multiphysics models, such as flexoelectricity, where the coupling between strain gradients and electric polarization introduces an intrinsic length scale that modifies contact behavior near boundaries \cite{robinson2012elucidating}. These results underscore the importance of microstructure-sensitive models for capturing contact phenomena at small scales — a central theme of the present work.

\section{Basic equations in strain gradient elasticity}
\label{sec2}
	
\noindent
In this section we summarize the fundamentals of the
Toupin--Mindlin strain-gradient elasticity theory \cite{Tou62, Min64} for
homogeneous elastic isotropic solids. For general background on higher-gradient materials and modern
treatments of strain-gradient theories, see \cite{bertram2023compendium, dell2017higher}.
We adopt the simplified strain-gradient model with a single length scale, as
employed previously in \cite{gourgiotis2018concentrated}, and reproduce only the pertinent
relations that will be used in the subsequent contact analysis.

Here, we assume equilibrium conditions and vanishing body forces and body dipoles. All equations are referred to a rectangular Cartesian coordinate system, $\partial_j(\,)\equiv \partial (\,)/\partial{x_j}$ where the Latin indices span the range (1, 2, 3). Indicial notation and summation convention is used throughout. For an isotropic and centrosymmetric material the strain energy density function is written as:
\begin{equation}
\begin{aligned}
W=\frac{1}{2}\lambda \, \varepsilon_{ii} \varepsilon_{jj}&+\mu \, \varepsilon_{ij} \varepsilon_{ij}+a_{1} \kappa_{iik} \kappa_{kjj}+a_{2}\kappa _{ijj} \kappa_{ikk}+a_{3}\kappa_{iik} \kappa_{jjk}\\
&+a_{4}\kappa_{ijk} \kappa_{ijk}+a_{5}\kappa_{ijk}\kappa_{kji} \, ,
\end{aligned}
\end{equation}	
where $u_p$ denote the Cartesian components of the displacement vector,
$\varepsilon_{ij} = \tfrac{1}{2}(\partial_i u_j + \partial_j u_i)$ those of the linear
symmetric strain tensor, and $\kappa_{ijk} = \kappa_{ikj} = \partial_i \varepsilon_{jk}$
the components of the third-order strain-gradient tensor. This is the so-called Form II version of gradient elasticity in Mindlin's terminology \cite{Min64}. In addition, $(\lambda, \mu)$ are the standard Lamé constants and $a_j$ ($j=1,...,5$) are the five additional material constants (gradient parameters) having dimensions of $[\text{force}]$. The simplified strain gradient elasticity suggests \cite{georgiadis2004dispersive}:
\begin{equation}
a_1=a_3=a_5=0, \qquad a_2=\lambda \ell^2/2 \,, \qquad  a_4=\mu \ell^2 \, ,
\end{equation}
where $\ell$ is the characteristic material length. We note that, throughout this work, we use this one-length-scale specialisation of
Mindlin’s form-II strain-gradient elasticity, which remains considerably simpler
than the full five-parameter isotropic theory while still capturing the essential
microstructural length-scale effects relevant for the present contact problem.

In this context, the constitutive equations in the context of the simplified theory of strain gradient elasticity can be written as:
\begin{equation}
\label{mono}
\tau_{jk}=\frac{\partial W}{\partial \varepsilon_{jk}}=\lambda \, \varepsilon_{qq} \delta_{jk}+2\mu \, \varepsilon_{jk} \, ,
\end{equation}
\begin{equation}
\label{dipo}
m_{ijk}=\frac{\partial W}{\partial \kappa_{ijk}}=\ell^2 \left( \lambda \, \kappa_{iqq} \delta_{jk}+2\mu \, \kappa_{ijk} \right)=\ell^2 \, \partial_i \tau_{jk} \, ,
\end{equation}
where $\delta_{jk}$ is the Kronecker delta, $\tau_{ij}$ are the components of the monopolar (Cauchy) stress tensor, and $m_{ijk}$ are the components of the dipolar (or double) stress tensor. According to Eqs. \eqref{mono} and \eqref{dipo}, the following symmetries for the monopolar and dipolar stress tensors are noticed:   $\tau_{ij}=\tau_{ji}$ and $m_{ijk}=m_{ikj}$. 

The equations of equilibrium and the corresponding traction boundary conditions are derived though variational considerations and assume the following form \cite{Min64}
\begin{equation}
\partial_j \left(\tau_{jk}-\partial_i m_{ijk} \right)=0 \quad \text{in} \quad V,
\end{equation}
\begin{equation}
\label{trP}					               
P_{k}^{(n)}=n_j \left(\tau_{jk}- \partial_i m_{ijk} \right)-D_j \left(n_i m_{ijk} \right)+\left(D_q n_q \right) n_i n_j m_{ijk} \quad \text{on} \quad S,
\end{equation}
\begin{equation}
\label{trR}
R_{k}^{(n)} = n_{i} n_{j} m_{ijk} \quad \text{on} \quad S,
\end{equation}
\begin{equation}
\label{edgeF}
E_{k} = \left\llbracket n_{i} k_{j} m_{ijk} \right\rrbracket \quad \text{on} \quad \mathcal{C},
\end{equation}
where $V$ is the region occupied by the body,   $S$ denotes its bounding surface, and $\mathcal{C}$ denotes every edge formed by the intersection of two portions, say   and $S_1$  and $S_2$ of the (closed) bounding surface $S$. The double brackets $\llbracket \, \rrbracket$ indicate the difference of the enclosed quantity as a given point on the edge is approached from either side. Also, $n_p$ is the outward unit normal to the boundary, $t_i$ is the unit tangent vector to the curve $\mathcal{C}$, and the vector $k_j$ is defined as $k_j=e_{jpq}t_p n_q$. Moreover, $D_j=\partial_j-n_j D$ is the surface gradient operator and $D=n_q\partial_q$ is the normal gradient operator.

Combining the above equations, the equations of equilibrium in terms of the displacement components are derived as
\begin{equation}
\label{eqdisp}
(\lambda + 2\mu) (1 - \ell^2 \nabla^2) \nabla (\nabla \cdot \mathbf{u}) 
- \mu (1 - \ell^2 \nabla^2) \nabla \times \nabla \times \mathbf{u} = 0 \, ,
\end{equation}
where $\nabla^2$ is the Laplace operator. We note that in the limit $\ell \to 0$, the Navier-Cauchy equations of classical linear isotropic elasticity are recovered from \eqref{eqdisp}. The fact that the material length multiplies the higher-order term reveals the singular-perturbation character of the strain-gradient theory and the emergence of associated boundary-layer effects.

\subsection{Plane strain conditions}
For a body that occupies a domain in the $(x,y)$-plane under conditions of plane strain, the displacement field assumes the following general form
\begin{equation}
u_{x} \equiv u_{x}(x, y) \neq 0, \quad u_{y} \equiv u_{y}(x, y) \neq 0, \quad u_{z}(x, y) = 0 \, ,
\end{equation}
where the $z$-axis is perpendicular to the ($x,y$)-plane. Under these circumstances, the components of the monopolar stress tensor $\tau_{pq}$ and the double-stress tensor $m_{rpq}$  have three and six independent in-plane components, respectively, that read
\begin{equation}
\begin{gathered}
\tau_{xx} = (\lambda + 2\mu) \frac{\partial u_{x}}{\partial x} + \lambda \frac{\partial u_{y}}{\partial y},  \quad
\tau_{yy} = (\lambda + 2\mu) \frac{\partial u_{y}}{\partial y} + \lambda \frac{\partial u_{x}}{\partial x}, \\
\tau_{xy} = \tau_{yx}=\mu \left( \frac{\partial u_{x}}{\partial y} + \frac{\partial u_{y}}{\partial x} \right),
\end{gathered}
\end{equation}
\begin{equation}
\begin{gathered}
  m_{xxx}= \ell^2 \frac{\partial \tau_{xx}}{\partial x}, \qquad   m_{xyy}= \ell^2 \frac{\partial \tau_{yy}}{\partial x} , \qquad  m_{yxx} = \ell^2 \frac{\partial \tau_{xx}}{\partial y}, \qquad m_{yyy}=\ell^2 \frac{\partial \tau_{yy}}{\partial y} \, ,\\
m_{yyx}=m_{yxy}=\ell^2 \frac{\partial \tau_{xy}}{\partial y} , \qquad   m_{xxy}=m_{xyx} =\ell^2 \frac{\partial \tau_{xy}}{\partial x}.
\end{gathered}
\end{equation}
In view of Eq. \eqref{eqdisp}, the equations of equilibrium can be written as:
\begin{equation}
\left( \lambda + 2\mu \right) \left( 1 - \ell^2 \nabla^2 \right) \left( \frac{\partial^2 u_x}{\partial x^2} + \frac{\partial^2 u_y}{\partial x \partial y} \right) + \mu\left( 1 - \ell^2 \nabla^2 \right) \left( \frac{\partial^2 u_x}{\partial y^2} - \frac{\partial^2 u_y}{\partial x \partial y} \right) = 0 \, ,
\end{equation}
\begin{equation}
\left( \lambda + 2\mu \right) \left( 1 - \ell^2 \nabla^2 \right) \left( \frac{\partial^2 u_x}{\partial x \partial y} + \frac{\partial^2 u_y}{\partial y^2} \right) + \mu \left( 1 - \ell^2 \nabla^2 \right) \left( \frac{\partial^2 u_y}{\partial x^2} - \frac{\partial^2 u_x}{\partial x \partial y} \right) = 0 \, .
\end{equation}
Finally, we note that in the case of a flat boundary defined by the unit normal vector ${\bm n}=(0,1)$, the force and dipole force tractions defined in Eqs. \eqref{trP}  and \eqref{trR} assume the following form:
\begin{equation}
\label{tract}
\begin{gathered}
P_{x}^{(n)} = \tau_{yx} - \frac{\partial m_{xyx}}{\partial x} - \frac{\partial m_{yyx}}{\partial y} - \frac{\partial m_{yxx}}{\partial x}, \qquad R_{x}^{(n)} = m_{yyx}, \\
P_{y}^{(n)} = \tau_{yy} - \frac{\partial m_{xyy}}{\partial x} - \frac{\partial m_{yyy}}{\partial y} - \frac{\partial m_{yxy}}{\partial x},
 \qquad
R_{y}^{(n)} = m_{yyy}.
\end{gathered}
\end{equation}
\section{Green's function: Concentrated normal force on the surface of a half-plane}
In this section the plane-strain problem of a half-plane under the action of a concentrated
normal force is considered within the context of strain-gradient elasticity
theory. Flamant-type surface loading problems in strain-gradient elasticity have also been
analysed by other authors using Fourier-transform techniques (see, e.g., Gao and
Zhou~\cite{gao2013strain} and references therein). In the present work, we follow the
earlier formulation of Georgiadis and Anagnostou~\cite{georgiadis2008problems} for the
simplified strain-gradient model and its subsequent extension to the complete Mindlin
form-II strain-gradient theory in Gourgiotis et al.~\cite{gourgiotis2018concentrated}. The
resulting solution serves as the Green's function for the subsequent analysis of the contact
problem.

Let $\mathcal{D}$ be the open half-plane defined by $-\infty < x < \infty$, $y \ge 0$, with a straight boundary at $y = 0$. The applied tractions are specified, in view of \eqref{tract},  as
\begin{equation}
\begin{aligned}
  P_{y}^{(n)}(x, y = 0) &= P \delta(x), \quad & P_{x}^{(n)}(x, y = 0) &= 0, \\
  R_{y}^{(n)}(x, y = 0) &= 0, \quad & R_{x}^{(n)}(x, y = 0) &= 0.
\end{aligned}
\end{equation}
where $\delta(x)$ is the Dirac delta distribution. Furthermore, since $\mathcal{D}$ is an unbounded region, the above boundary conditions are supplemented by the regularity conditions at infinity
\begin{equation}
\label{Reg}
\tau_{pq}, \, m_{pqk} \to 0 \quad \text{as} \quad r=\sqrt{x^2+y^2} \to \infty
\end{equation}
The traction boundary value problem is efficiently tackled using the Fourier transform method, as detailed in Gourgiotis et al. \cite{gourgiotis2018concentrated}. Here, we will present only the results that are relevant for the analysis of the contact problem that will be examined next. The final expressions for the surface displacements can be written as \cite{gourgiotis2018concentrated}
\begin{align}
  u_{x}\left( x,y=0 \right) &=\frac{P}{\mu \pi}\int_0^{\infty} A_x(\xi)\sin(x \xi)d\xi= -\frac{P\left( 1-2\nu  \right)}{4\mu } \sign \left( x \right)\left( 1-{{e}^{-\left| x \right|/\ell }} \right) + R_{1}\left( x \right), \label{Flamant1}\\
  u_{y}\left( x,y=0 \right) &=\frac{P}{\mu \pi}\int_0^{\infty} A_y(\xi)\cos(x \xi)d\xi= -\frac{P\left( 1-\nu  \right)}{\pi \mu }\left( \ln \left| x \right| + K_{0}\left[ \frac{\left| x \right|}{\ell} \right] \right) + R_{2}\left( x \right), \label{Flamant2}
\end{align}
where $K_0[x]$ is the modified Bessel function of the second kind, $\sign(x)$ is the signum function and $\nu$ is the Poisson's ratio. Further, $R_1(x)$ and $R_2(x)$ are continuous and bounded functions as $x \to 0$, which assume the following form
\begin{align}
  R_{1}\left( x \right) &= \frac{P}{\pi \mu }\int_{0}^{\infty} \left[ A_{x}\left( \xi \right) + \frac{1-2\nu}{2\ell^{2} \xi \gamma^{2}} \right] \sin \left( \xi x \right) \, d\xi, \\
  R_{2}\left( x \right) &= \frac{P}{\pi \mu }\int_{0}^{\infty} \left[ A_{y}\left( \xi \right) -  (1-\nu)\left( \xi^{-1} - \gamma^{-1} \right) \right] \cos \left( \xi x \right) \, d\xi.
\end{align}
with
\begin{equation}
  A_{x}(\xi) = -\frac{2(1-\nu)(1-2\nu)\ell^2\xi\gamma + 2(1-2\nu(2-\nu))\ell^2\xi^2 - (3-2\nu)\nu + 1}{T},
  \end{equation}
  \begin{equation}
  \label{Ay}
  A_{y}(\xi) = \frac{(1-\nu) \left(\left[ (3-2\nu)\gamma + 4(2-\nu)\xi \right]\ell^2\xi\gamma + 2(1-\nu)\gamma + (1-2\nu)\xi + (3-2\nu)\ell^2\xi^3\right)}{\gamma T},
\end{equation}
and  
\begin{equation}
\begin{aligned}
&\gamma \equiv \gamma(\xi)=\sqrt{\ell^{-2}+\xi^2} \, , \\ &T \equiv T(\xi)=2\xi \left[ \left( 6-4\nu \right)\ell^{4} \xi^{2} \gamma^{2} + \left( 1-\nu \right) \left( 2 \ell^{4} \xi \gamma \left( \gamma^{2} + \xi^{2} \right) + 1 \right) \right] \,.
\end{aligned}
\end{equation}
Note that the first terms on the RHS of Eqs \eqref{Flamant1} and \eqref{Flamant2} represent the classical elasticity displacement solutions. Hence, since $K_0(x) = -O(\ln |x|)$  as $x \to 0$, it is concluded from Eq. \eqref{Flamant2} that the logarithmic singularity of normal component of the surface displacement, $u_y$, predicted by the classical elasticity is eliminated in the context of the theory of strain gradient elasticity and hence the normal displacement remains finite as $\abs{x} \to 0$. This result will play a crucial role in analysis of the flat punch. For completeness, we further note that in the context of the simplified theory of strain gradient elasticity, the discontinuity of the tangential surface displacement $u_x$ attained in the classical elasticity solution disappears. As $\ell \to 0$, the displacement field in gradient elasticity converges to the classical elasticity Flamant solution \cite{barber2022elasticity}.

\begin{figure}[h]
\centering
 \includegraphics[scale=0.35]{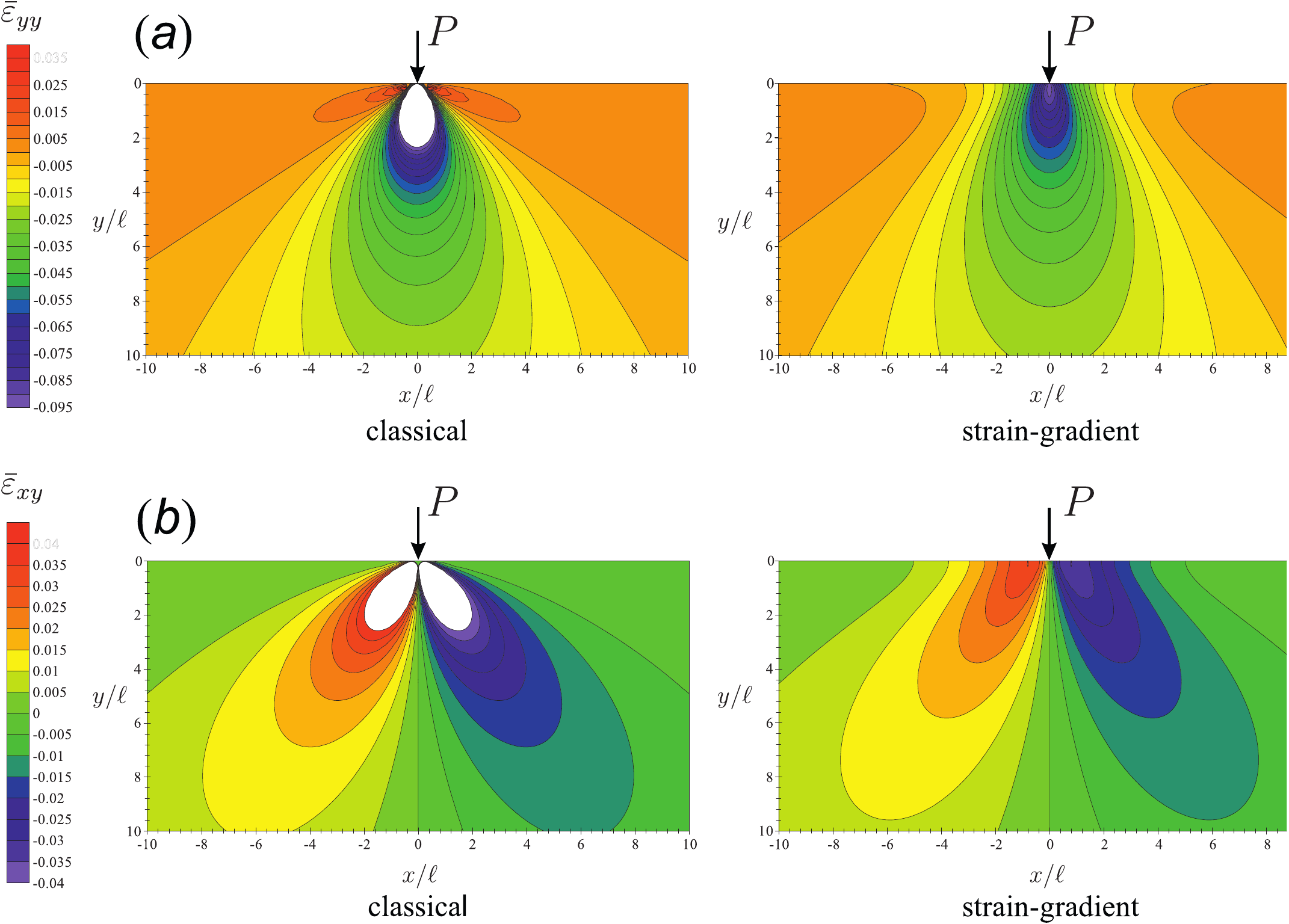}
\caption{Contour plots of normalized normal strain $\bar{\varepsilon}_{yy}= \mu \ell \varepsilon_{yy}/P$ (top row) and normalized shear strain $\bar{\varepsilon}_{xy}=\mu \ell \varepsilon_{xy}/P$ (bottom row) under a concentrated load for a material with $\nu=0.3$ \cite{gourgiotis2018concentrated}. Left column: Classical elasticity results showing singular strain fields in the vicinity of the load. Right column: Strain gradient elasticity predictions exhibiting bounded and spatially localized strains.}
\label{contours}
\end{figure}

To illustrate the regularizing effect of strain gradient elasticity, Figure~\ref{contours} (compiled here from the results of \cite{gourgiotis2018concentrated}) compares strain contours obtained from classical and strain gradient formulations for a concentrated surface load $P$. The left column shows classical elasticity predictions for the (normalized) normal and shear strains, $\bar \varepsilon_{yy}$ and $\bar \varepsilon_{xy}$, respectively, while the right column displays the corresponding fields in strain gradient elasticity. In the classical case, the strain fields exhibit a singular behavior of the form $\sim r^{-1}$ near the load application point. By contrast, the strain gradient elasticity solution yields smooth contours with finite values, capturing both the confinement of strain near the source and the suppression of classical singularities. Similar bounded and regularised strain contours are obtained for other values of the
Poisson's ratio in $[0,0.5]$; the case $\nu = 0.3$ is shown here as a representative
example.

Finally, we note that for the formulation of two-dimensional contact problems, it is standard practice to express surface kinematics in terms of the displacement gradient, which eliminates arbitrary constants of integration associated with rigid-body motions \cite{johnson1987contact}. In this context, the tangential gradient of the normal displacement at the surface of the half-plane can be computed from Eq.~\eqref{Flamant2} as
\begin{equation}
\label{dispgrad}
{{\left. \frac{d{{u}_{y}}}{dx} \right|}_{\left( x,y=0 \right)}}=-\frac{P}{\pi \mu }\int_{0}^{\infty }{\,\xi {{A}_{y}}(\xi )\sin (\xi x)d\xi }.
\end{equation}
Asymptotic analysis reveals that this quantity behaves as $O(x \log|x|)$ as $|x|\to 0$, and 
hence remains bounded at the origin. This regularity is in marked contrast to the singular 
behavior predicted by classical or couple-stress elasticity, reflects the smoothing influence 
of strain gradient theory, and is pivotal in analyzing the contact problem that follows, 
where it leads to integral equations with a regular (non-singular) kernels rather than the Cauchy-type singular kernels of classical contact mechanics (see Section 4).

\section{The flat punch problem in strain gradient elasticity}
\begin{figure}[H]
\centering
 \includegraphics[scale=0.17]{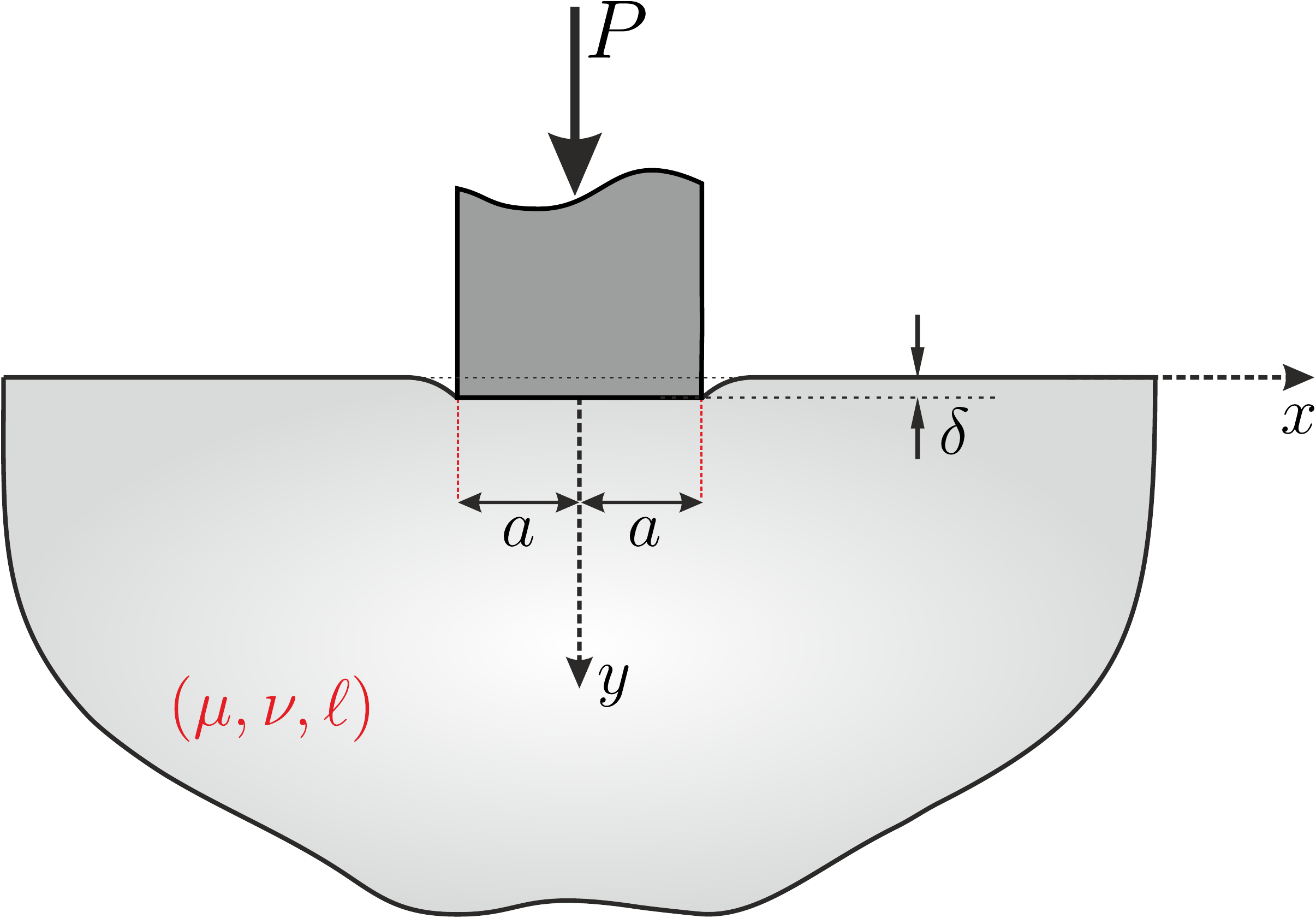}
\caption{Indentation of an elastic half-plane by a rigid flat punch.
The elastic half-plane is characterized by the parameters $(\mu,\nu,\ell)$
and governed by strain-gradient elasticity theory. The punch has half-width
$a$ and the indentation depth is denoted by $\delta$.}
\label{Flat}
\end{figure}

We now proceed to examine the contact problem of a rigid flat punch of width $2a$
indenting an elastic half-plane. The system, illustrated in Fig.~\ref{Flat}, is
governed by the equations of strain-gradient elasticity. A Cartesian coordinate
system $Oxyz$ is introduced, with its origin at the centreline of the geometry.
The indenter has sharp square corners and is sufficiently long in the $z$-direction,
so that plane strain conditions prevail. The punch is pressed onto the
surface by a concentrated load $P$ applied at its centreline; in the plane-strain setting,
this load has dimensions of force per unit length in the $z$-direction and produces an
indentation depth $\delta$, together with a normal contact traction in the region
directly beneath the punch. The precise extent of the actual contact zone (full contact
versus partial separation) will be determined in the subsequent analysis. We restrict
our study to indentations where the punch does not tilt, keeping the interface parallel
to the undeformed surface of the solid.

The analysis focuses on both the deformation inside and outside the contact region, as well as the stress distribution beneath the indenter. Two complementary approaches are employed: an asymptotic analysis near the punch corners and a full-field solution via integral equations using the solution for the concentrated (Flamant) problem as the pertinent Green's function. Notably, the same problem has been solved in the context of couple-stress elasticity by Gourgiotis et al. \cite{gourgiotis2016two} using a similar approach.
\subsection{Asymptotic analysis}\label{SecAsympt}
\begin{figure}[h]
\centering
 \includegraphics[scale=0.38]{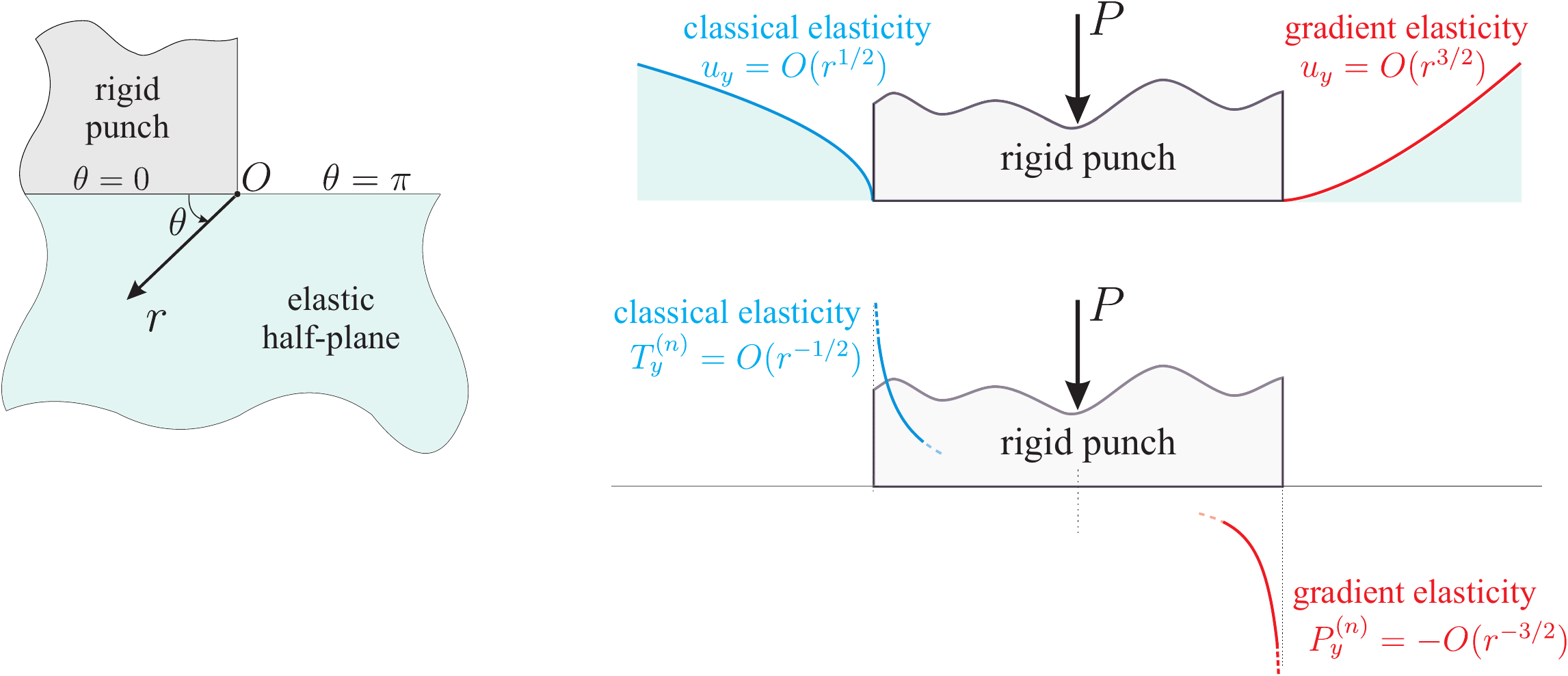}
\caption{ Expanded view of the right corner ($x=a$) of the rigid punch where the origin of the polar coordinate system is taken (left). Schematic representation of the deformation and pressure distribution at the edges of the rigid punch indenting an elastic half-plane (right).}
\label{Knein}
\end{figure}

Before proceeding to the full field solution, a Knein-Williams asymptotic analysis is carried out to capture the leading-order behavior of the main fields near the edges of the contact region, as shown in Figure~\ref{Knein}.  This analysis reveals qualitative features of the near-tip deformation and stress behavior that differ significantly from classical elasticity \cite{barber2018contact} and even from couple-stress formulations \cite{gourgiotis2011problem}. Our derivation closely follows the framework developed in \cite{gourgiotis2010problem} for notched solids under remote loading in strain gradient elasticity; we omit detailed calculations and report only the main results.

In the polar coordinate system $(r,\theta)$ centered at the left edge of the punch (see Figure~\ref{Knein}, left), the half-plane occupies the sector $0 \le \theta \le \pi$. The boundary $\theta=0$ corresponds to the frictionless indenter interface, while $\theta=\pi$ corresponds to the traction free surface. The associated traction and kinematic boundary conditions for frictionless and smooth contact are (see also Section 4.2):

\begin{equation}
\label{INindenter}
P_{r}^{(n)}(r, 0) = 0, \quad R^{(n)}_{r}(r, 0) = 0, \quad R^{(n)}_{\theta}(r,  0) = 0, \quad \frac{\partial u_{\theta}(r, 0)}{\partial r} = 0,
\end{equation}
\begin{equation}
\label{OUTindenter}
P^{(n)}_{r}(r, \pi) = 0, \quad P^{(n)}_{\theta}(r, \pi) = 0, \quad R^{(n)}_{r}(r, \pi) = 0, \quad R^{(n)}_{\theta}(r, \pi) = 0.
\end{equation}
where the analytical expressions of the tractions in polar coordinates for a boundary defined by $\bm{n}=\bm{e}_{\theta}$ are given in \cite{gourgiotis2010problem}\footnote{see Eqs (14), (15) and (19)-(26) in \cite{gourgiotis2010problem}.}.

The equilibrium equations, written in terms of the displacement field, take the form:    
\begin{align}
&s_{r} - \ell^2 \left( \nabla^{2} s_{r} -  r^{-2} s_{r} -  2r^{-2} \partial_{\theta} s_{\theta} \right) = 0, \label{asympsol1} \\
&s_{\theta} - \ell^2 \left( \nabla^{2} s_{\theta} - r^{-2} s_{\theta} + 2r^{-2} \partial_{\theta} s_{r} \right) = 0,\label{asymptsol2}
\end{align}
where $\nabla^2 = \partial_{r}^{2} +   r^{-1}\partial_r + r^{-2} \partial_\theta^2$ is the 2D Laplacian, and $(s_r, s_\theta)$ are auxiliary stress-like functions defined as:
\begin{align*}
s_{r} &= 2(1 - \nu) \partial_{r} \left( \partial_{r} u_{r} + \frac{1}{r} \partial_{\theta} u_{\theta} + \frac{u_r}{r} \right) - (1 - 2\nu) \frac{1}{r} \partial_{\theta} \left( \partial_{r} u_{\theta} - \frac{1}{r} \partial_{\theta} u_r + \frac{u_\theta}{r} \right), \\
s_{\theta} &= 2(1 - \nu) \frac{1}{r} \partial_{\theta} \left( \partial_{r} u_{r} + \frac{1}{r} \partial_{\theta} u_{\theta} + \frac{u_r}{r} \right) + (1 - 2\nu) \partial_{r} \left( \partial_{r} u_{\theta} - \frac{1}{r} \partial_{\theta} u_r + \frac{u_\theta}{r} \right).
\end{align*}
Following the Knein-Williams asymptotic technique, the displacement field can be written in the following form as $r \to 0$
\begin{equation}
u_{r}(r, \theta) = r^{p} U_{r}(\theta), \qquad u_{\theta}(r, \theta) = r^{p} U_{\theta}(\theta),
\end{equation}
where  $p$ is (in general) a complex number and $U_r(\theta)$  and $U_{\theta}(\theta)$ are angular shape functions.

Retaining only the dominant singular terms for the asymptotic analysis (i.e. the terms multiplied by the characteristic length), we derive a general solution of the field equations \eqref{asympsol1} and \eqref{asymptsol2} in the form \cite{gourgiotis2010problem}
\begin{equation}
\begin{aligned}
  u_{r} &= r^{p} \left[ A_{1} \cos((p-1)\theta) + A_{2} \cos((p+1)\theta) + A_{3} \cos((p-3)\theta) \right] \\
  & \enskip + r^{p} \left[ B_{1} \sin((p-1)\theta) + B_{2} \sin((p+1)\theta) + B_{3} \sin((p-3)\theta) \right] \, ,
\end{aligned}
\end{equation}
\begin{equation}
\begin{aligned}
  u_{\theta} &= r^{p} \left[ -A_{2} \sin((p+1)\theta) - A_{3} \frac{(p+5-8\nu)}{(p-7+8\nu)} \sin((p-3)\theta) + A_{4} \sin((p-1)\theta) \right] \\
  &\enskip+ r^{p} \left[ B_{2} \cos((p+1)\theta) + B_{3} \frac{(p+5-8\nu)}{(p-7+8\nu)} \cos((p-3)\theta) + B_{4} \cos((p-1)\theta) \right] \, .
\end{aligned}
\end{equation}
Utilizing then the boundary conditions, \eqref{INindenter} and \eqref{OUTindenter}, retaining only the most singular
terms, we derive a homogeneous system of eight algebraic equations for the eight constants $A_b$ and $B_b$ (with $b=1,2,3,4$) which has non trivial solutions when the determinant of the system equals zero. However, not all of these solutions are physically permissible according to the energy criterion (see, for example, \cite{barber2022elasticity,gourgiotis2010problem}), which limits the number of acceptable eigenvalues. It can further be checked that the strain energy $U$  per unit length (along the z-axis) in a small circular area of radius $r_0$ around the corner of the indenter is given by  $U= \int_{0}^{\pi} \int_{0}^{r_0} W \, r \, dr d\theta$. In our case the strain-energy density   behaves at most as
\begin{equation}
W \sim \left( \frac{\partial \varepsilon_{ij}}{\partial r} \right)^2 \sim \left( \frac{\partial^2 u_i}{\partial r^2} \right)^2 = O(r^{2p-4}),
\end{equation}
Consequently, the strain energy can be written in the form
\begin{equation}
U = (\text{const.}) \int_{0}^{r_0} r^{2p-3} \, dr \, ,
\end{equation}
which is bounded in the vicinity of the corner point, if and only if $2p-3>-1 \Rightarrow p>1$. This leads to the main acceptable eigenvalue $p = \frac{3}{2}$. In this case, the solution of the algebraic system yields:
\begin{equation}
\begin{gathered}
A_1 = \dfrac{2 (3 - 8\nu)(9 - 8\nu) A}{3 (11 - 16\nu)}, \quad
A_2 = -\dfrac{(23 - 16\nu) A}{3 (11 - 16\nu)}, \quad
A_3 \equiv A, \quad
A_4 = \dfrac{2 (9 - 8\nu)^2 A}{3 (11 - 16\nu)}, \\
B_1 = 0, \quad B_2 = 0, \quad B_3 = 0, \quad B_4 = 0.
\end{gathered}
\end{equation}
Here $A$ is the (unknown) amplitude of the leading-order
hypersingular term in the contact pressure which controls the intensity of the tensile edge tractions; its value will be fixed later
by matching with the full strain-gradient solution.
Note also that $p = 1$  is also an acceptable eigenvalue, as it results in constant monopolar stresses and strains with zero higher-order stresses. However, this eigenvalue does not contribute to the normal surface displacement or the $J$-integral \cite{gourgiotis2009plane}.

At the vicinity of the corner and below the contact region ($\theta=0$) the normal traction $P_{\theta}^{(n)}$ turns out to be hypersingular while the normal displacement $u_{\theta}$  outside the contact region and close to the corners of the flat punch ($\theta=\pi$) exhibits a cusp-like deformation, i.e.:
\begin{align}
\label{asymptP}
P_{\theta }^{\left( n \right)}=-\frac{8A\mu \left( 5-4\nu  \right)\,{{\ell }^{2}}}{(11-16\nu )}\,{{r}^{-3/2}}\,  \quad &\text{for} \quad \theta=0 \, , \\
\label{asymptu}
u_{\theta} = \frac{32 A (1-\nu) (7-4\nu)}{3 (11 - 16\nu)} r^{3/2}  \quad &\text{for} \quad \theta=\pi .
\end{align}
Note that the classical elasticity asymptotic solution for the same problem suggests:
\begin{alignat}{2}
&T_{\theta }^{\left( n \right)}= O\left( r^{-1/2} \right) \qquad &&\text{ for } \quad  \theta=0, \label{classaympt1} \\
&u_{\theta} = O\left( r^{1/2} \right)                      \qquad &&\text{ for } \quad \theta=\pi. \label{classaympt2}
\end{alignat}
Not that the expressions \eqref{asymptP} and \eqref{asymptu} describe the local (inner) singular perturbation solution as $r \to 0$ for fixed $\ell>0$, where the strain-gradient terms dominate in a neighbourhood of the punch edge. The classical displacement and traction asymptotics (Eqs \eqref{classaympt1} and \eqref{classaympt2}) are recovered from the full strain-gradient solution in an outer region away from the edge as $\ell/a \to 0$.

Figure \ref{Knein} (right) presents schematically the asymptotic behaviour of the surface normal displacement and the pressure distribution (normal traction) at the edges of the smooth flat punch indenting an elastic half-plane for classical and strain gradient elasticity. The smooth frictionless contact zone gives rise to a one-parameter asymptotic field, in contrast to the two-parameter fields observed in crack problems in gradient elasticity \cite{gourgiotis2009plane}. Moreover, according to the polar coordinate system in Fig. \ref{Knein}, the normal displacement $u_{\theta}$ outside the contact zone (i.e.  $\theta=\pi$) should be positive, which implies that the parameter $A$ should be positive too, $A>0$. This, in turn, implies that the pressure at the corner points \eqref{asymptP}, ($P_{\theta}^{(n)}=P_y^{(n)}=p(x)$ for $\theta=0$) of the punch is \textit{negative} i.e. “adhesive” (i.e. tensile) contact stresses are attained close to the vicinity of the contact region. Furthermore, the pressure shows hypersingular behavior ($\sim r^{-3/2}$), as opposed to the square-root singularity ($\sim r^{-1/2}$) observed in classical theory. These results will be further supported by the exact integral equation analysis to follow. It is remarked that unlike classical elasticity, the strain field at the edge of the contact zones remains bounded, exhibiting $O(r^{1/2})$ behavior as $r \to 0$.

A physically revealing exercise is to examine the force and moment equilibrium over a small circular region of radius \( r_0 \) centered at the edge of the indenter. Using the asymptotic fields derived earlier, one finds that nonzero edge forces $E_q$ appear at the arc–line junctions — i.e., at the corners formed where the semi-circular contour meets the flat boundary. These edge forces exhibit a square-root singular behavior, stemming from the \( r^{-1/2} \) scaling of the relevant dipolar stress components entering \eqref{edgeF}. In fact, by summing the contributions from (i) the contact tractions $P_y^{(n)}$ beneath the smooth indenter, (ii) the distributed force and dipole-force tractions $(P_k^{(n)}, R_k^{(n)})$ along the arc, and (iii) the localized edge forces $E_k$ at the junctions, we can explicitly verify that local force and moment equilibrium is satisfied. This serves as a nontrivial consistency check for the asymptotic solution and underscores the physical necessity of edge forces in enforcing balance laws in strain gradient elasticity. Similar verifications have been carried out in the context of crack problems \cite{gourgiotis2010problem} and Flamant-type concentrated load problems \cite{gourgiotis2018concentrated} in strain gradient elasticity.

Finally, we note that the present formulation is restricted to small strains and linear
elastic response. Very close to the punch corners, additional mechanisms (such as
plasticity, nonlinear viscoelasticity or damage) are expected to relax the stress
concentrations. The fields derived here should therefore be interpreted as a
gradient-regularised linear-elastic benchmark, applicable outside a small process zone
near the corners where such nonlinear effects become dominant.

\subsection{Bilateral contact: Adhesive approach}
We begin our analysis by assuming that the surface of the elastic half-plane remains flat in the contact region upon indentation, and that the contact area is enforced to coincide with the width of the flat punch (i.e., $2a$). In the strain-gradient setting, we adopt the following contact idealization along the surface $y=0$: the contact is frictionless (vanishing tangential traction) and smooth, in the sense that all double tractions on the surface are taken to be zero. Thus, no independent higher-order contact actions are transmitted across the interface; outside the contact region, the surface is traction-free. Under these circumstances,the following traction boundary conditions hold for frictionless and smooth contact (symmetric around $x=0$):
\begin{equation}
\label{BCsBi}
\begin{aligned}
  & P_{y}^{(n)}(x,0) = 0, \quad \text{for} \quad |x| > a, \\ 
  & P_{x}^{(n)}(x,0) = 0, \quad R_{x}^{(n)}(x,0) = 0, \quad R_{y}^{(n)}(x,0) = 0, \quad \text{for} \quad -\infty < x < \infty.
\end{aligned}
\end{equation}
Beneath the indenter, the normal contact traction is given by  
\begin{equation}
\label{Inside}
P_{y}^{(n)}(x,0) = p(x), \quad \text{for} \quad |x| < a.
\end{equation}
The contact pressure \( p(x) \) satisfies the following properties:  
\begin{equation}
\label{prop(t)}
p(x) = 0 \quad \text{for} \quad |x| > a, \quad \text{and} \quad p(x) = p(-x) \quad \text{for} \quad |x| < a.
\end{equation}
Additionally, the pressure distribution satisfies the equilibrium condition  
\begin{equation}
\label{Comple}
\int_{-a}^{a} p(x) \,dx = P.
\end{equation}
Furthermore, the following kinematic constraint applies beneath the indenter:  
\begin{equation}
\label{flat}
\left. \frac{d u_{y}(x)}{dx} \right|_{y=0} = 0, \quad \text{for} \quad |x| < a.
\end{equation}  
Since the indented surface is unbounded, the above boundary conditions must be supplemented by the regularity conditions \eqref{Reg} at infinity. 

Next, we proceed with the formulation of the corresponding integral equation for the boundary value problem (BVP) presented in Eqs \eqref{BCsBi}. Suppose the surface of the half-plane is subjected to a distributed normal load $p(t)$. The resulting stress and displacement fields can be determined by superposition using the Flamant solution as the relevant Green's function i.e., by treating the distributed load as the limiting case of a set of point loads of magnitude $p(t)dt$.  It is important to note that the Flamant solution automatically satisfies the traction-free boundary conditions \eqref{BCsBi}. Based on this observation and employing Eq. \eqref{dispgrad} in conjunction with \eqref{Inside} and \eqref{prop(t)}, the tangential derivative of the normal displacement at the surface of the half-plane takes the form:  
\begin{equation}
\begin{split}
\left. \frac{d u_{y}}{dx} \right|_{y=0} &= -\frac{1}{\pi \mu} 
\int_{0}^{\infty} \left[ \int_{-\infty}^{+\infty} P_y^{(n)}(t,0) \, dt \right] 
\xi A_{y}(\xi) \sin \left( \xi (x - t) \right) d\xi  \\
&= -\frac{1}{\pi \mu} \int_{-\infty}^{\infty} P_y^{(n)}(t,0) K(x - t) \, dt=-\frac{1}{\pi \mu} \int_{-a}^{a} p(t) K(x - t) \, dt \, ,
\end{split}
\end{equation}
and hence from the flatness condition \eqref{flat}, we derive the governing integral equation of the flat punch contact problem in strain-gradient elasticity
\begin{equation}
\label{HIE0}
\text{f.p.} \int_{-a}^{a} p(t) K(x - t) \, dt = 0, \quad \text{for} \quad |x| \leq a.
\end{equation}
where
\begin{equation}
\label{Kern}
K(x - t) =\frac{d \Lambda(x-t)}{dt}= \int_{0}^{\infty} \xi A_{y}(\xi) \sin \left( \xi (x - t) \right) d\xi ,
\end{equation}
\begin{equation}
\label{Lern}
\Lambda(x-t)=\int_{0}^{\infty} A_{y}(\xi) \cos \left( \xi (x - t) \right) d\xi \ ,
\end{equation}
where $A_y(\xi)$ is defined in \eqref{Ay}. We emphasize that the kernel $K(z)$ is regular with \( K(z) = O\left( z \ln |z| \right) \) as \( z \to 0 \).  The integral equation \eqref{HIE0} must be interpreted in the finite-part sense (f.p.) due to the hypersingular behavior of the pressure distribution at the edges of the contact area. Indeed, as $t \to \pm a$, we have, according to Eq. \eqref{asymptP}, $p(t) = O\left( (a^2 - t^2)^{-3/2}\right)$.
As a result, the equilibrium condition \eqref{Comple} is also enforced in the finite-part sense.

A marked difference between contact and crack problems within the context of gradient elasticity is that in the former case, the kernel of the integral equation remains regular, and the hypersingularity arises from the pressure distribution (density function) at the contact boundary. In contrast, in crack problems, the integral equation is hypersingular due to the kernel, while the displacement gradient (density function) remains bounded.

The approach of Junghanns et al. \cite{junghanns2010integral} will be now employed in order to bring the hypersingular integral equation \eqref{HIE0} into a weakly singular integral equation with a logarithmic kernel, which is better suited for both analytical study and numerical implementation. The details of the analytical procedure below are given in Appendix A.  In particular, we look for solutions of the form:
\begin{equation}
\label{Prim}
\frac{d\Pi(t)}{dt} = p(t) - C
\end{equation}
where $\Pi(t)$ is an unknown function considered as a generalized primitive of the pressure, and $C$ is an arbitrary constant. Due to the hypersingular behavior of the pressure at the edges of the contact region (see Eq. \eqref{asymptP}), $\Pi(t)$ exhibits the following asymptotic behavior:
\begin{equation}
\Pi(t) = O\left( \left( a^2 - t^2 \right)^{-1/2} \right) \quad \text{as} \quad t \to \pm a.
\end{equation}
Moreover, since the pressure is an even function, $\Pi(t)$ is odd, i.e., $\Pi(t) = -\Pi(-t)$ for $|t| < a$, and hence
\begin{equation}
\label{comple2}
\int_{-a}^{a} \Pi(t) \, dt = 0.
\end{equation}
Employing the equilibrium equation in \eqref{Comple} and using \eqref{fpInt}, we derive that $C=P/(2a)$. The hypersingular integral equation in \eqref{HIE0} can be brought now into the form of weakly singular integral equation with a logarithmic kernel with $\Pi (t)$ being the unknown function. The final form of the integral equation becomes
\begin{equation}
\label{WIE1}
\frac{\kappa}{2\ell^2} \int_{-a}^{a} \Pi(t) \ln |x - t| \, dt + \int_{-a}^{a} \Pi(t) N(x - t) \, dt = \frac{P}{2a} \int_{-a}^{a} K(x - t) \, dt, \quad |x| \le a \,,
\end{equation}
where
\begin{equation}
\kappa = \frac{(1 - \nu)(7 - 4\nu)}{5 - 4\nu} \,,
\end{equation}
and $N\left( x-t \right)$ is a regular kernel defined in \eqref{RegN}. The solution of \eqref{WIE1} together with the complementary condition \eqref{comple2} is obtained using a Gauss-Chebyshev quadrature after appropriate normalization and taking into account the presence of the logarithmic kernel. As shown in Appendix~B, after normalization with respect to the half-width $a$ and  the applied load $P$, the solution depends only upon the microstructural ratio  $\ell/a$ and on Poisson’s ratio $\nu$. An outline of the numerical procedure is given in Appendix B. Once $\Pi(t)$ is determined the pressure under the indenter is evaluated using \eqref{Prim}. 

The surface normal displacement outside the contact area ($\abs{x}>a$) becomes then
\begin{equation}
u_y(x,0)=\frac{1}{\pi \mu} \int_{-a}^{a} p(t) \Lambda(x - t) \, dt=-\frac{P}{\pi \mu} \left\{ \int_{-a}^a \frac{\Pi(t)}{P} K(x-t)dt-\frac{1}{2a}\int_{-a}^a \Lambda(x-t)dt \right\},
\end{equation}
whereas the corresponding surface displacement in classical elasticity is \cite{johnson1987contact}
\begin{equation}
u_y(x,0)=-\frac{P(1-\nu)}{\pi \mu} \, \ln\left[\frac{x}{a}+\sqrt{\frac{x^2}{a^2}-1}\, \right], \qquad \abs{x}>a.
\end{equation}
Both equations are exact up to an arbitrary constant  insofar as the punch displacement cannot be related to a fixed point at infinity.

\begin{figure}[h]
\centering
 \includegraphics[scale=0.47]{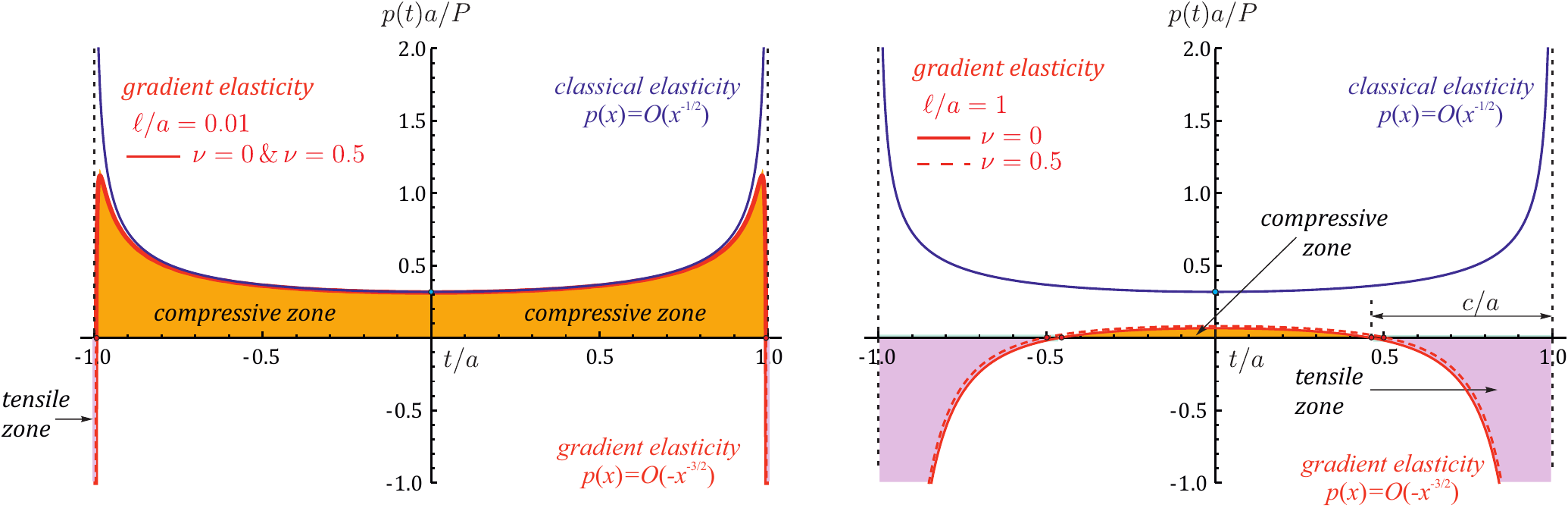}
\caption{Distribution of the normalized pressure $p(t)a/P$ below the indenter ($t/a$) in strain gradient elasticity (red line) and in classical elasticity (blue line) (left column) $\ell/a=0.01$  and $\nu=(0,0.5)$   (right column) $\ell/a=1$  and  $\nu=(0.,0.5)$. The half-width of
the tensile zone is denoted by $c$, so that $c/a$ measures the extent of the region where the pressure is negative.}
\label{press}
\end{figure}

\begin{figure}[h]
\centering
 \includegraphics[scale=0.36]{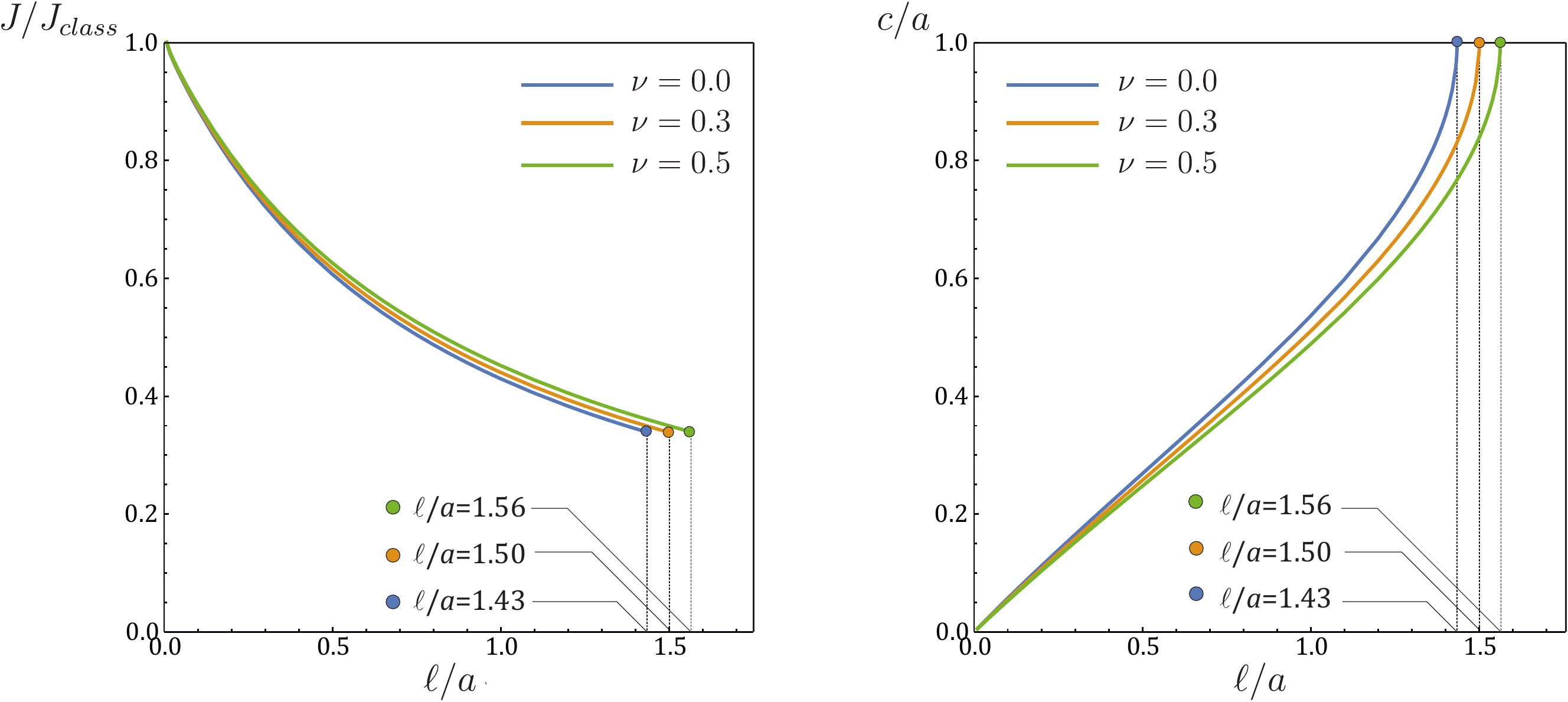}
\caption{Variation of the ratio of the $J$-integrals in strain gradient elasticity and classical elasticity, $J/J_{\text{class}}$, and the ratio $c/a$ of the tensile traction zone width to contact half-length, both plotted with respect to the length scale ratio $\ell/a$ and selected values of the Poisson's ratio.}
\label{Jratio}
\end{figure}

Figure \ref{press} illustrates the variation of the normalized pressure \(a\,p(t)/P\) below the indenter as a function of the normalized distance \(t/a\) for different microstructural ratios \(\ell/a\) and Poisson’s ratios \(\nu\). It is observed that the pressure becomes negative as \(x \to \pm a\), indicating the presence of a tensile zone near the edges of the contact region. As the microstructural ratio \(\ell/a\) decreases, the pressure in gradient elasticity converges in a pointwise manner to the classical pressure: \(p(t) = \left( P/\pi \right) \left( a^2 - t^2 \right)^{-1/2}\) (Fig. \ref{press}, left column). Conversely, as \(\ell/a\) increases, the tensile zone $2c$ expands (Fig. \ref{press}, right column). In fact, beyond a critical threshold of $\ell/a$, the tensile zone spans the entire contact region, i.e., $2c=2a$, and the interface is entirely subjected to tensile tractions (see also Fig. \ref{Jratio}, right). The effect of Poisson’s ratio on the pressure is minor. For small values of
$\ell/a$ the pressure profile depends only very weakly on $\nu$, since the
strain-gradient solution approaches the classical flat-punch result, for which
the pressure distribution is independent of Poisson's ratio. For larger
$\ell/a$ (e.g.\ $\ell/a = 1$) a slight dependence on $\nu$ can be detected
(e.g.\ in the location where the pressure changes sign), but the dominant
control parameter remains the microstructural ratio $\ell/a$.

Note also that although the pressure exhibits a hypersingular behavior and becomes negative at the edges of the contact region, the equilibrium condition in \eqref{Comple} remains valid in the finite part sense. This behavior is typical for finite-part (Hadamard) integrals, where the integrand can be hypersingular and negative yet the integral itself remains finite and positive, preserving equilibrium.

Beyond the stress and displacement fields, it is insightful to examine the energy flow
near the contact edge through the $J$-integral and its dependence on the microstructural
length ratio $\ell/a$. To this end, we evaluate the $J$-integral in the present plane strain gradient
setting in order to characterize energetically the tendency of the contact edge to
advance or recede. Physically, the $J$-integral plays the role of a configurational (Eshelby-type)
force associated with an infinitesimal change in the contact width, in direct
analogy with the energy-release rate in fracture mechanics. In the adhesive-like regime
studied here, where negative hypersingular edge tractions may arise even under an
overall compressive load $P$, the $J$-integral provides a natural energetic measure of the stability
of the full-contact configuration.

\begin{figure}[H]
\centering
 \includegraphics[scale=0.6]{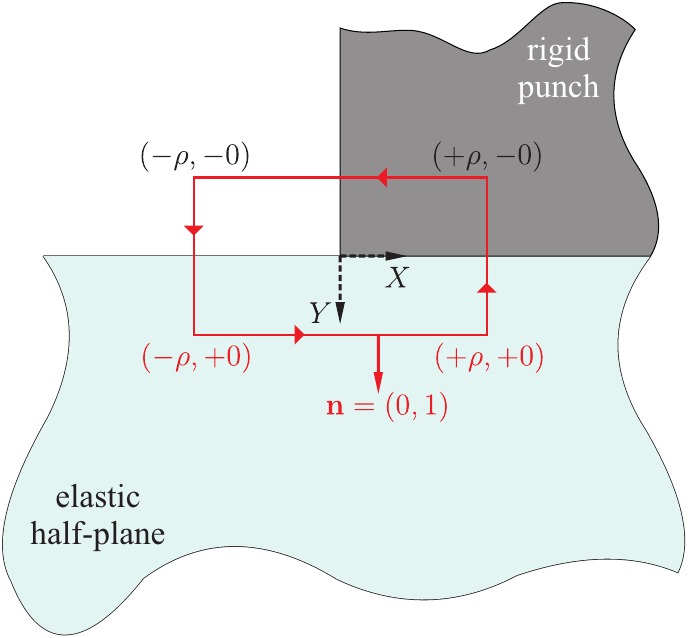}
\caption{Rectangular-shaped contour surrounding the left edge of the indenter.}
\label{contour}
\end{figure}

In what follows, we adopt the expression of the $J$-integral for Mindlin's form-II
strain-gradient elasticity derived by Georgiadis and Grentzelou~\cite{georgiadis2006energy},
who also proved its path-independence for quasi-static, homogeneous isotropic materials.
Related $J$-type integrals and energy–momentum tensors for other gradient elasticity
models have been proposed earlier in the literature (see, e.g., \cite{lam2004size}). In the present case, the $J$-integral is defined as  
\begin{equation}
\label{J0}
J = \int_{\Gamma} \left( W \, dy - \left[ P_q^{(n)} \frac{\partial u_q}{\partial x} 
+ R_q^{(n)} D \left( \frac{\partial u_q}{\partial x} \right) \right] d\Gamma \right) \, ,
\end{equation}
where $\Gamma $ is a piecewise, smooth, simple, two-dimensional contour in the $\left( x,y \right)$-plane surrounding the edge of the contact region. For the evaluation of the $J$-integral, we consider a rectangular contour $\Gamma$ surrounding the left edge of the indenter, with vanishing height along the $y$-direction as $\rho \to 0$ (see Fig. \ref{contour}). Such a contour was first introduced by Freund \cite{freund1972energy} and has been employed in various generalized continuum theories for the evaluation of the ERR in crack problems (see e.g. \cite{Geo03,gourgiotis2009plane}). 
The advantage of using this type of contour is that it allows us to employ only the
asymptotic near-edge stress and displacement fields, while, as $\rho \to 0$, the contribution
of the strain energy density $W$ in \eqref{J0} vanishes. Note that, since the
$J$–integral is path independent in the present homogeneous, quasi-static setting
\cite{georgiadis2006energy}, any contour encircling the edge (e.g. a
circular contour in polar coordinates) would in principle be admissible.

It should be noted that an extended definition of the $J$-integral in strain gradient elasticity, accounting for possible contributions from edge forces, was proposed by Sciarra and Vidoli~\cite{sciarra2012role}. This formulation introduces an additional term of the form $\llbracket E_q \, u_{q,x} \rrbracket$ ($q=x,y$), where $E_q$ are the edge forces defined in \eqref{edgeF} (using the jump notation $\llbracket \cdot \rrbracket$ introduced in Section~2). In the present configuration, this edge-force correction vanishes identically: the nonzero edge force acts on the side of the contour where the displacement gradient vanishes, and vice versa. A similar cancellation occurs in pure mode I and mode II crack problems in strain gradient elasticity \cite{gourgiotis2009plane}, however, this contribution may become nonzero in more general situations involving mixed-mode loading or more complex boundary conditions \cite{sciarra2012role}.

\noindent To facilitate the calculations, a coordinate system $(X,Y)$ is attached to the left edge of the punch. Then, in view of the boundary conditions \eqref{BCsBi} and taking into account that the elastic region is defined only for $Y>0$, the $J$-integral assumes the following form
\begin{equation}
J = -\lim_{\rho \to 0^+} \int_{-\rho}^{\rho} P_{y}^{(n)} \frac{\partial u_{y}}{\partial X} \, dX \, ,
\end{equation}
where along the line $\left( -\rho ,+0 \right)$ to $\left( +\rho ,+0 \right)$ we have that $\mathbf{n}=\left( 0,1 \right)$ and therefore the asymptotic fields, according to \eqref{asymptP} and \eqref{asymptu}, read
\begin{equation}
    P_{y}^{(n)} = \frac{8\mu \ell^2 A (5-4\nu)}{11-16\nu} X^{-3/2}, \quad X > 0.
\end{equation}
\begin{equation}
    u_{y} = -\frac{32 A (1-\nu) (7-4\nu)}{3(11-16\nu)} (-X)^{3/2}, \quad X < 0.
\end{equation}
The parameter $A$ is evaluated by matching of the asymptotic solution for the pressure to the analytical solution obtained through the integral equation approach as shown in Appendix B.

Combining the above results, the  integral becomes
\begin{equation}
\label{JFish}
    J =
    -\frac{128 A^2 \mu \ell^2 (1-\nu) (5-4\nu) (7-4\nu)}{(11-16\nu)^2} 
    \lim_{\rho \to 0^+} \int_{-\rho}^{\rho} X_+^{-3/2} X_-^{1/2} \, dX.
\end{equation}
The product of distributions inside the integral \eqref{JFish} is obtained using Fisher's theorem (see e.g. \cite{Geo03}, \cite{GouPic14}), i.e., the operational relation  
\begin{equation}
    \left( X_{+} \right)^{-1-\xi} \left( X_{-} \right)^{\xi} = -\pi \delta(X) \left[ 2\sin (\pi \xi) \right]^{-1},
\end{equation}
with $ \xi =1/2$ and employing the fundamental property of the Dirac delta distribution $\delta(X)$. In view of the above, the $J$-integral assumes the final form:
\begin{equation}
\label{JSGE}
    J = \frac{64 A^2 \mu \ell^2 \pi (1-\nu) (5-4\nu) (7-4\nu)}{(11-16\nu)^2} 
    = \frac{P^2 \pi (1-\nu) (7-4\nu)}{\mu a (5-4\nu)} \left( \frac{a}{\ell} \right)^2 \mathcal{K_I}^2.
\end{equation}
where \( \mathcal{K_I}\equiv \mathcal{K_I}\left( \ell /a, \nu \right) \) is the stress intensity of the hypersingular pressure which depends  on the ratio \( \ell /a \) and \( \nu \).  
The definition of \( \mathcal{K_I} \) and its relation to the asymptotic parameter \( A \) are given in Appendix B (see Eq. (B9)). The classical elasticity \( J \)-integral is given as  
\begin{equation}
    J_{\text{class}} = \frac{P^2 (1-\nu)}{4\pi \mu a},
\end{equation}
\noindent and thus the ratio becomes
\begin{equation}
    \frac{J}{J_{\text{class}}} = \frac{4\pi^2 (7 - 4\nu)}{(5 - 4\nu)} \left( \frac{a}{\ell} \right)^2\mathcal{K_I}^2.
\end{equation}

Figure \ref{Jratio} illustrates two key indicators of interface behavior as the length scale ratio $\ell/a$ increases.\footnote{\scriptsize Please note that in the published version of this article (J.~Mech.~Phys.~Solids 210 (2026) 106527, \url{https://doi.org/10.1016/j.jmps.2026.106527}), the curves in the left panel of Fig.~\ref{Jratio} were inadvertently stretched in the vertical direction during the graphical preparation of the figure. In addition, the labels $\nu=0$ and $\nu=0.5$, together with the corresponding critical values of $\ell/a$, were interchanged in both panels. The figure is corrected here; all equations, results and conclusions remain unaffected.} The left panel shows the ratio $J/J_{\text{class}}$, which quantifies the energetic strengthening introduced by strain gradient effects: as $\ell/a$ grows, the resistance to contact length variation increases significantly compared to classical elasticity. The right panel displays the evolution of the tensile zone width through the ratio $c/a$, where $c$ denotes the extent of the tensile region near the contact edges. For $0 < \ell/a < 1$, the growth of $c/a$ is approximately linear in $\ell/a$ and almost independent of $\nu$, but becomes markedly nonlinear as $\ell/a$ exceeds unity (in which case $c \approx 0.5a$), eventually culminating at a critical threshold where $c = a$ and the entire contact region enters a tensile state. This threshold depends solely on Poisson’s ratio $\nu$, and lies in the range $1.43$–$1.56$.

The results for the $J$-integral quantify the energetic cost associated with changes in
the contact length. While $J$ is often associated with pull-out or crack growth under
tensile loading, its relevance extends to compressive scenarios as well. In the
adhesive-like regime studied here, negative hypersingular edge tractions arise even when
the total applied force $P$ is compressive. In such cases, detachment near the edges can
still become energetically favourable if the $J$-integral exceeds a critical
material-dependent threshold. This situation mirrors classical adhesion models
(e.g.~\cite{kendall1971adhesion,johnson1971surface}), but it emerges here purely from
geometrical and microstructural effects, without invoking any explicit traction–separation
law or cohesive energy. In a simplified description, the interface between the punch and
the surface remains bonded and stable as long as $J < J_{\text{crit}}$ (with
$J_{\text{crit}}$ an interface property), and transitions toward the partially detached
solution once this bound is exceeded. Thus, strain gradient elasticity embeds an intrinsic
energetic criterion for edge separation, applicable whether the overall loading is tensile
or compressive.

\subsection{Unilateral contact: Partial separation}

The previously considered solution, based on a fully constrained (or 'adhesive') contact assumption, leads to the rather surprising result: the pressure distribution beneath the indenter becomes tensile near the edges of the contact zone. This behavior arises from the imposed condition that the surface of the half-plane remains perfectly flat under the rigid punch. While such an assumption is justified in classical elasticity or in couple-stress formulations \cite{Zis14, gourgzisis2019}, the emergence of hypersingular and negative contact stresses in the context of strain gradient elasticity suggests that this constraint may no longer be physically appropriate in the absence of adhesion. Of course, if cohesive or adhesive forces were explicitly included, such a configuration might still be sustained. 

\begin{figure}[h]
\centering
 \includegraphics[scale=0.55]{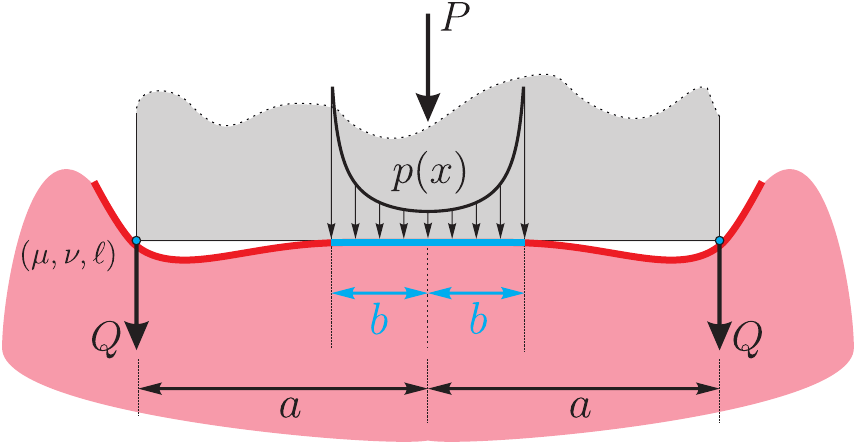}
\caption{Schematic representation of the pressure beneath the indenter highlighting partial contact: separation occurs near the punch edges, with contact sustained only in the central zone.}
\label{separation}
\end{figure}

We may now relax the assumption of full contact across the entire punch face. Accordingly, the problem is re-examined under the alternative hypothesis that separation could occur beneath the indenter, motivated by the appearance of negative stresses in the adhesive-type solution (Section~4.2). In this setting, the extent of the central contact region is not imposed a priori but determined as part of the solution. The simplest admissible assumption is that contact is maintained only over a central strip of width $2b$ (symmetric with respect to the $x$-axis), flanked by separation gaps near the indenter edges. In addition, concentrated contact forces $Q$ appear at the endpoints $x = \pm a$, where the punch geometry terminates abruptly. As will be shown, the resulting pressure distribution $p(x)$ within the central contact region is entirely positive and exhibits the classical square-root singularity at its boundaries. A schematic representation of this partially separated configuration is given in Figure~\ref{separation}. 

A qualitatively similar mechanical response (i.e., localized contact, edge separation, and concentrated reactions), has also been observed in higher-order contact problems involving beams, thin plates and cylindrical shells (see Barber, \cite{barber2018contact}, Chapter 13.4). Moreover, partial-contact and separation phenomena can arise even within classical elasticity when thermal effects are present. Notably, Barber \cite{barber1973indentation} showed that elevating the temperature of the indenter beyond a critical threshold leads to separation and a reduction in the contact area. A similar outcome has been reported in the context of couple-stress thermoelasticity \cite{ZisGou15}. These observations underscore that partial detachment is not an peculiar feature of strain gradient elasticity, but rather a generic manifestation of higher-order structural or coupled-field effects.

In the present case a new set of traction boundary conditions are introduced for a frictionless and smooth contact with reference to Figure \ref{separation}:
\begin{align}
  &P_{y}^{(n)}(x,0) = p(x), && \text{for } |x| < b, \label{BCsSep1}\\
  &P_{y}^{(n)}(x,0) = Q \delta(x \pm a), && \text{for } x = \pm a, \label{BCsSep2} \\
  &P_{y}^{(n)}(x,0) = 0, && \text{for } |x| > b \text{ and } x \ne \pm a, \\
  &P_{x}^{(n)}(x,0) = 0, && \text{for } -\infty < x < \infty, \\
  &R_{x}^{(n)}(x,0) = 0, && \text{for } -\infty < x < \infty, \\
  &R_{y}^{(n)}(x,0) = 0, && \text{for } -\infty < x < \infty.
\end{align}
The following complementary condition ensures total equilibrium:
\begin{equation}
\label{SepEqui}
\int_{-b}^{b} p(x)\,dx + 2Q = P,
\end{equation}
where here $Q$ (with $0 < Q \le P/2$) represents the magnitude of the concentrated vertical forces
applied at the edges of the indenter, and $p(x) \ge 0$ denotes the pressure distribution over
the central contact zone.  From the standpoint of Mindlin's strain-gradient variational
formulation, the same concentrated forces at $x = \pm a$ can equivalently be interpreted as
edge (line) forces at the junctions between different boundary segments (i.e. surface-to-edge
interactions). In the present half-plane geometry, however, treating $Q$ as Dirac-type
contributions within the surface normal traction is fully consistent with the Flamant-type
Green’s functions employed and leads to an equivalent description of the contact reactions.

The pressure satisfies:
\begin{equation}
p(x) = 0 \quad \text{for} \quad |x| > b, \qquad p(x) = p(-x) \quad \text{for} \quad |x| < b.
\end{equation}

In addition, the following kinematic boundary conditions are imposed:
\begin{align}
& \frac{d u_y}{dx}(x,0) = 0, && \text{for} \quad |x| \leq b, \label{Sepflat}\\
& u_y(\pm a, 0) = u_y(x, 0), && \text{for} \quad |x| \leq b. \label{SepComp}
\end{align}

The first condition enforces that the indenter remains flat in the contact region, while the second ensures compatibility of vertical displacements between the center and the indenter edges ensuring additionally that no tilting occurs. It is important to note that the second condition is only applicable within the framework of strain gradient elasticity, since the corresponding displacements due to the concentrated loads \( Q \) at \( x = \pm a \) remain finite — a feature not shared with classical elasticity, where such loads would lead to logarithmic singularities (as discussed in Section 3). Moreover, since the indented surface extends over an unbounded domain, the above boundary conditions must be supplemented by regularity conditions at infinity given in \eqref{Reg}.

We now derive the governing integral equation for the partially separated configuration. The starting point remains the same:
\begin{equation}
\frac{d u_y}{d x}(x,0) = -\frac{1}{\pi \mu} \int_{-\infty}^{\infty} P_y^{(n)}(t,0) \, K(x - t) \, dt,
\end{equation}
which, using the boundary conditions \eqref{BCsSep1}–\eqref{BCsSep2} and the properties of the Dirac delta, yields now
\begin{equation}
\frac{d u_y}{d x}(x,0) = -\frac{1}{\pi \mu} \left[ Q K(x + a) + Q K(x - a) + \int_{-b}^{b} p(t) \, K(x - t) \, dt \right] \, .
\end{equation}

The flatness condition \eqref{Sepflat} imposed on the contact region \( |x| \leq b \) leads to the following integral equation:
\begin{equation}
\label{SepIE0}
\int_{-b}^{b} p(t) \, K(x - t) \, dt = -Q \left[ K(x + a) + K(x - a) \right], \qquad \text{for } |x| \leq b.
\end{equation}

As in the bilateral (adhesive type) contact formulation, we employ the same representation for the pressure function $p(t)$ in terms of a primitive function $\Pi(t)$ as defined in  \eqref{Prim}.  The constant $C$ is then evaluated from the equilibrium condition \eqref{SepEqui} in conjunction with \eqref{fpInt}, yielding
\begin{equation}
\label{SepC}
C= \dfrac{P}{2b} - \dfrac{Q}{b}.
\end{equation}
Substituting \eqref{Prim} into \eqref{SepIE0}, and employing Eqs \eqref{comple2}, \eqref{SepC} and \eqref{HypertoLog}, the integral equation becomes
\begin{equation}
\label{SepIE1}
\frac{\kappa}{2\ell^{2}} \int_{-b}^{b} \Pi(t) \ln|t - x| \, dt 
+ \int_{-b}^{b} \Pi(t) N(x - t) \, dt = h(x), \qquad |x| < b,
\end{equation}
with
\begin{equation}
\label{hxre}
h(x) = \left( \frac{P}{2b} - \frac{Q}{b} \right) \int_{-b}^{b} K(x - t) \, dt 
+ Q \left[ K(x - a) + K(x + a) \right].
\end{equation}
Here, the regular kernel $N(x - t)$ is defined again as in \eqref{RegN}, whereas the function $h(x)$ is odd  with Hölder regularity $h \in C^{2 - \epsilon}[-b, b]$.

We emphasize that the constant $C$ depends on the (unknown) concentrated forces $Q$ and the (also unknown) half-contact width $b$, and thus cannot be independently specified at this stage. Consequently, the integral equation \eqref{SepIE1} (and also \eqref{SepIE0}) admits infinitely many solutions for $\Pi(t)$, corresponding to pressure profiles $p(t)$ exhibiting endpoint singularities of order $(b^2 - t^2)^{-3/2}$. However, following the approach of Junghanns et al. \cite{junghanns2010integral}, a unique solution may be obtained if the pressure $p(t)$ exhibits a square-root singular endpoint behavior  near the contact edges, i.e. $p(t)=O(b^2-t^2)^{-1/2}$ as $t \to \pm b$. This condition implies that the primitive $\Pi(t)$ must vanish at the endpoints so that
\begin{equation}
\label{limitcond}
\lim_{t \to \pm b}\Pi(t) (b^2-t^2)^{1/2}=0.
\end{equation}
Therefore, in the unilateral contact case, $\Pi(t)$ remains bounded and vanishes at the endpoints, exhibiting an $O\left((b^2 - t^2)^{1/2}\right)$ asymptotic behavior. As a consequence, the parameter $A$ in the near-edge asymptotic expressions \eqref{asymptP} and \eqref{asymptu} must vanish, eliminating the leading-order singular term. This leads to a smoother variation of the normal displacement outside the contact zone, with $u_y \sim r^{5/2}$, where $r$ denotes the distance from the edges of the contact region at $x = \pm b$.

An equivalent more physically transparent explanation for the vanishing of the leading hypersingular term in the partial separation case is to observe that the contact front at $x = \pm b$ is not a fixed boundary, but a free (moving) interface. In such settings, quasi-static equilibrium requires that no net energy flux be delivered to the front, that is, the configurational force must vanish. Consequently, the $J$-integral computed just around the contact edge satisfies $J\bigl|_{x\to \pm b}=0$. This further implies that the observed contact gap is an intrinsic consequence of the material length scale $\ell$ and cannot be closed simply by increasing the applied load $P$. This effect manifests as a persistent surface waviness, potentially altering the way friction laws should be modeled at microstructural scales.

From the asymptotic analysis in Section \ref{SecAsympt}, the coefficient $A$ multiplying the $r^{-3/2}$ traction singularity is directly proportional to this energy flux (Eq. \eqref{JSGE}). Thus, the condition $J = 0$ implies $A = 0$. Enforcing this vanishing flux condition is therefore equivalent to the regularity/uniqueness criterion expressed in \eqref{limitcond}, and both routes yield the same square-root singular behavior for the pressure distribution in the central contact zone:

\begin{equation}
p(t)=O\bigl((b^2-t^2)^{-1/2}\bigr) \, , \quad \text{as} \quad t \to \pm b \, .
\end{equation}
Further, using similar arguments, it can be readily shown that the normal surface displacement assumes the form
\begin{equation}
\label{SepDisp}
\begin{aligned}
u_y(x,0) 
=- \frac{P}{\pi \mu} \Bigg\{
  \int_{-b}^b \frac{\Pi(t)}{P}\,K(x-t)\,dt
  - \frac{1}{b}\left(\frac{1}{2} - \frac{Q}{P}\right)\int_{-b}^b \Lambda(x-t)\,dt \\
  \quad
  - \frac{Q}{P}\left[\Lambda(x+a) + \Lambda(x-a)\right]
\Bigg\}.
\end{aligned}
\end{equation}

The solution of the integral equation \eqref{SepIE1} proceeds numerically, following the same discretization and collocation framework described in Appendix B. In contrast to the adhesive case, the problem now involves two additional unknowns: the magnitude of the concentrated edge force $Q$ and the central contact length $2b$.

The separation problem is solved by iterating on the unknown normalized half-contact width $b/a$.
For a prescribed value of $\ell/a$ and a trial $b/a \in (0,1)$, the ratio $\ell/b$ is
computed and used to assemble the kernel in the integral equation \eqref{SepIE1}, which is
treated in nondimensional form (see Appendix~B.2). For small values of
$\ell/a$, where the solution is close to the classical full-contact case, the iteration is
initialized with $b/a$ close to $1$. The equation is then solved numerically for $\Pi(t)$,
and the endpoint regularity condition \eqref{limitcond} is enforced to determine the
concentrated reactions $Q$. The displacement compatibility condition \eqref{SepComp} between the central contact plateau and the punch corners is imposed in the form $u_y(0) = u_y(\pm a)$; at
iteration $k$ this is monitored via the residual $\mathcal{R}^{(k)} := u_y^{(k)}(0) - u_y^{(k)}(a)$.
The value of $b/a$ is updated until $|\mathcal{R}^{(k)}| < \epsilon$. The overall algorithm is
summarized in Table~\ref{tab:iterative}. In all cases examined, the resulting pressure
$p(t)$ is strictly positive in $[-b,b]$ and zero outside, confirming the admissibility of
the partial separation solution and indicating that no additional contact regions appear.

The full scheme is summarized in Table~\ref{tab:iterative}:

\begin{center}
\small
\begin{tabular}{|l|}
\hline
Input: $\ell/a$, tolerance $\epsilon$ \\
\hline
Choose initial guess $b^{(0)}/a \in (0,1)$ (for small $\ell/a$, take $b^{(0)}/a$ close to 1) \\
\hline
For $k = 0,1,2,\dots$ iterate: \\
\hline
\quad Compute $\ell/b^{(k)}$ \\
\quad Solve integral equation \eqref{SepIE1} to obtain $\Pi^{(k)}(t)$ (in terms of $Q^{(k)}/P$) \\
\quad Enforce endpoint regularity for $\Pi^{(k)}(t)$ $\Rightarrow$ determine $Q^{(k)}$ \\
\quad Evaluate $u_y^{(k)}(0)$ and $u_y^{(k)}(a)$, set \\
\quad\quad $\mathcal{R}^{(k)} = u_y^{(k)}(0) - u_y^{(k)}(a)$ \\
\quad Check: $|\mathcal{R}^{(k)}| < \epsilon$? \\
\quad\quad Yes $\Rightarrow$ stop \\
\quad\quad No $\Rightarrow$ update $b^{(k+1)}/a$, repeat \\
\hline
\end{tabular}
\captionof{table}{Iterative solution procedure for the separation problem.}
\label{tab:iterative}
\end{center}

\noindent Once the iterative scheme converges, the pressure distribution $p(t)$ is reconstructed from $\Pi(t)$. 
In all cases examined, $p(t)$ is found to be strictly positive within the contact interval $[-b,b]$, 
as expected from the consistency of the formulation. This provides a direct confirmation of the physical admissibility 
of the partial separation solution.

\begin{figure}[h]
\centering
 \includegraphics[scale=0.27]{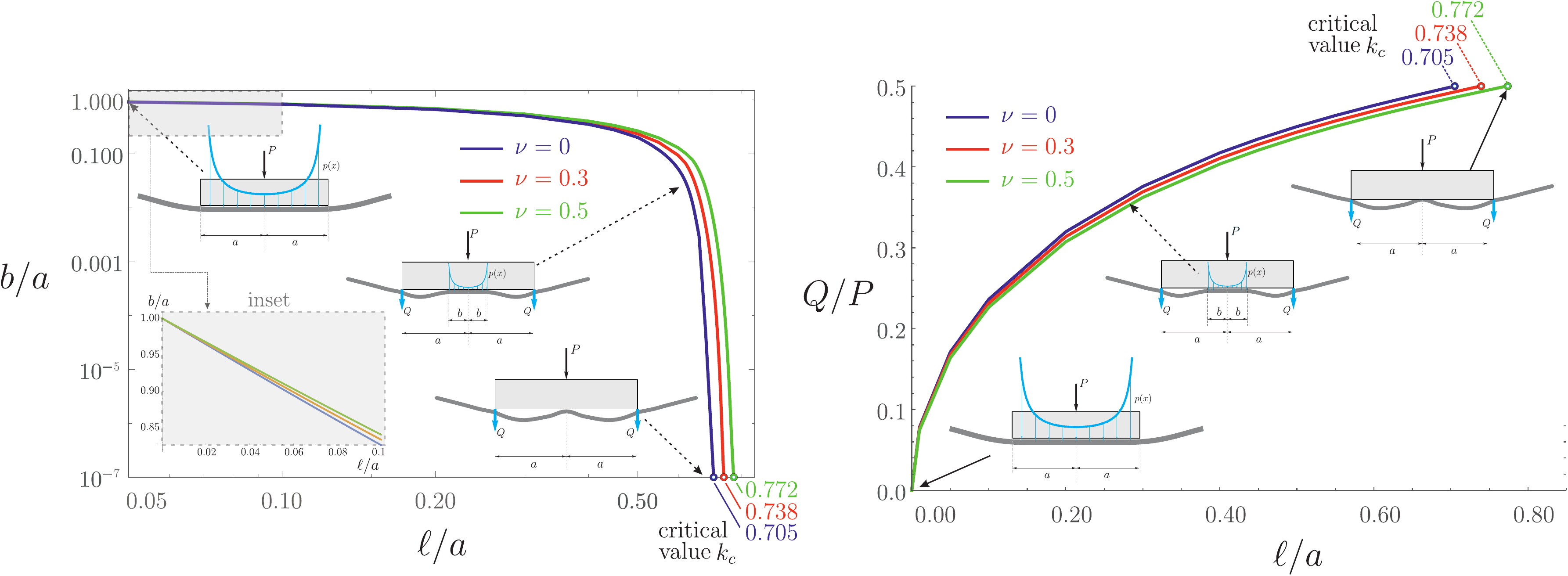}
\caption{Evolution of the half–contact length ratio $b/a$ and normalized edge force $Q/P$ versus $\ell/a$ for selected values of the Poisson's ratio. The main plot shows $b/a$ on a logarithmic scale to capture its rapid decay as $\ell/a \to k_c$, while the inset presents the same data on a linear scale, highlighting the nearly linear variation of $b/a$ for small $\ell/a$. The contact zone vanishes ($b \to 0$) at a critical $\ell/a = k_c$, beyond which the indenter loads exclusively through the two edge reactions with $Q = 0.5 P$.}
 \label{SepResults}
\end{figure}

Figure~\ref{SepResults} illustrates representative numerical results for the normalized pressure distribution and the associated values of $b/a$ and $Q/P$ as functions of the microstructural ratio $\ell/a$. Firstly, it is observed that as the microstructural ratio $\ell/a$ increases, the central contact region narrows; that is, the half-contact length $b/a$ decreases monotonically, while the fraction of the total load carried by the concentrated edge forces $Q/P$ increases, eventually approaching $1/2$ as $b/a \to 0$. Notably, for small $\ell/a$ (say, $\ell/a < 0.1$), the decrease in $b/a$ is linear, reflecting a relatively weak microstructural effect in this regime. To make this trend more visible, an inset is included where $b/a$ is plotted on a linear scale (as opposed to the logarithmic scale of the main panel), highlighting its nearly linear variation at small $\ell/a$. However, as $\ell/a$ approaches a critical value $k_c$ (the critical $\ell/a$ ratio), $b/a$ drops rapidly to zero. This critical threshold, which lies in the range $k_c \in [0.705, 0.775]$ for $\nu \in [0, 0.5]$, marks the point beyond which no finite-width contact region can be sustained. The solution then reduces to a superposition of two symmetric point contacts at $x = \pm a$. This limiting regime corresponds to the full detachment of the central portion of the punch and complete load transfer to the indenter edges, a configuration qualitatively analogous to the superposition of two Flamant solutions.

These results demonstrate how strain gradient elasticity energetically favors contact localization at geometric discontinuities, such as indenter corners. Owing to its inherent resistance to sharp strain gradients, it promotes edge-supported contact configurations and detachment, in contrast to the uniformly distributed contact predicted by classical elasticity. In the opposite limit, as $\ell/a \to 0$, the strain gradient solution converges to the classical elasticity solution. Both solutions share the same square‐root pressure singularity, thus, the strain‐gradient solution converges uniformly to the classical solution on every compact subset of the open interval $(-a,a)$. In contrast, the adhesive solution exhibits a negative hypersingularity at the contact edges, which implies that the singular behaviors at the endpoints differ in both strength and sign in every neighborhood of $x=\pm a$.

\begin{figure}[h]
\centering
 \includegraphics[scale=0.5]{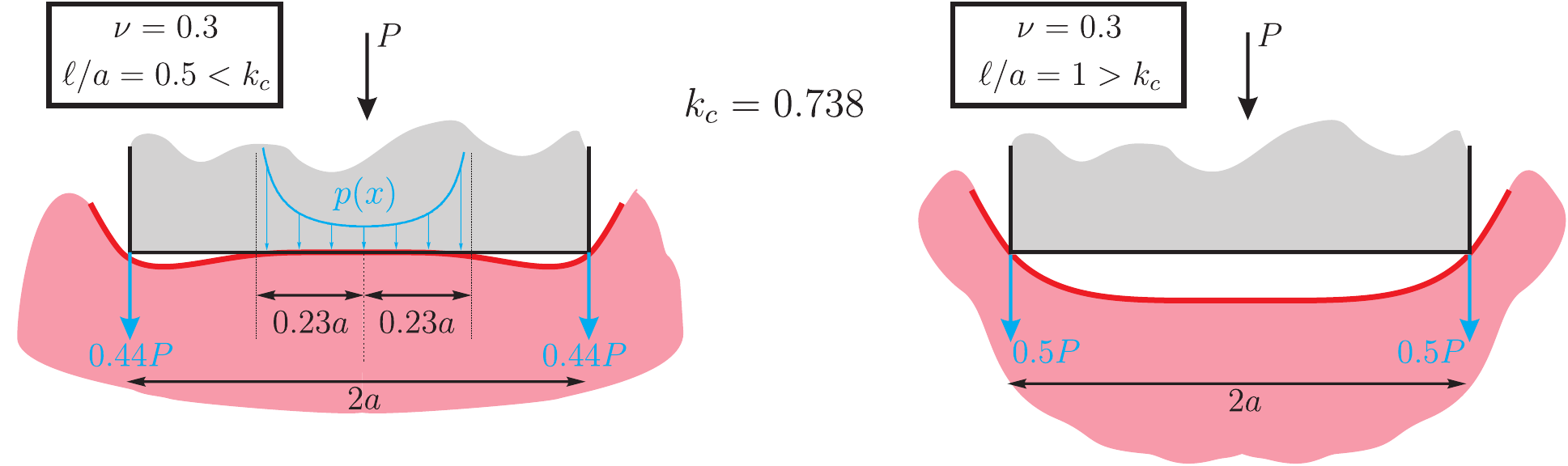}
\caption{Representative contact configurations in the separation regime for $\nu = 0.3$. Left: $\ell/a = 0.5 < k_c$, partial contact with central zone and edge forces $Q = 0.44\,P$. Right: $\ell/a = 1 > k_c$, complete detachment of the central region, with edge contact only and $Q = 0.5 P$.}
 \label{SepResults2}
\end{figure}

To better illustrate  how the contact region evolves across the critical ratio $k_c$, we consider the case $\nu = 0.3$ for which $k_c=0.738$. Figure~\ref{SepResults2} presents numerical results of two representative contact configurations. On the left, for $\ell/a = 0.5 < k_c$, a finite central contact zone of width $2b$ is preserved, while two concentrated edge forces $Q = 0.44 P$ act at $x = \pm a$. On the right, for $\ell/a = 1 > k_c$, the central region detaches entirely ($b = 0$), and the total load $P$ is supported solely by the two edge reactions of magnitude $Q = 0.5 P$ each. This transition illustrates how strain gradient elasticity progressively shifts contact support toward the edges, with the critical threshold $k_c$ marking the onset of fully edge-supported indentation.

In addition to the pressure profiles and contact configurations, Figure~\ref{SepResults2} also displays the exact surface displacement profile $u_y$ for each case, computed using the integral expression~\eqref{SepDisp}. While the displacement remains continuous in all formulations, including classical elasticity, the strain gradient model yields enhanced smoothness near the contact edges. As discussed earlier, the regularity condition~\eqref{limitcond} in the separation case enforces the vanishing of the asymptotic coefficient $A$, leading to a displacement variation of the form $u_y \sim r^{5/2}$ (with $r$ measured from the contact edges), implying that both slope and curvature remain bounded. In contrast, the adhesive case admits a nonzero $A$, resulting in a cusp-like behavior $u_y \sim r^{3/2}$, where the slope is finite but the curvature diverges. Lastly, the numerically imposed compatibility condition~\eqref{SepComp} is clearly satisfied when $\ell/a<k_c$, confirming the internal consistency of the solution.

\section{Conclusions}

This work revisits the classical flat-punch indentation problem in the
framework of strain-gradient elasticity, uncovering new behaviours driven
by the interplay between contact geometry and the intrinsic material
length scale of the theory. By embedding higher-order stress measures
into the continuum description, strain-gradient elasticity naturally
predicts nonlocal effects and contact responses that are unattainable in
classical elasticity.

Two physically distinct regimes have been analysed. In the first,
corresponding to full contact beneath the punch, the pressure field
exhibits a hypersingular profile with tensile (adhesive-like) tractions
near the contact edges. These tensile zones act as effective adhesive
regions sustained purely by geometric constraints and microstructural
resistance, without invoking any cohesive zone or surface energy, thus
introducing a bilateral type of contact. The associated path-independent
$J$-integral remains finite and, in fact, falls below its classical
counterpart as the length-scale parameter grows, indicating an energetic
strengthening of the interface within the full-contact configuration.
At the same time, the surface displacement outside the contact shows a
markedly smoother behaviour compared to classical elasticity, underscoring
the regularising power of gradient effects.

Relaxing the full-contact constraint leads to a second, partial-separation
regime in which only a central strip supports positive pressure, while the
edges detach and the load is shared between the central pressure zone and
two concentrated reactions at the punch corners. Imposing a classical
square-root singularity in the interior --- which is tantamount to
requiring zero configurational force ($J=0$) at the free contact front ---
yields a unique solution. As the ratio $\ell/a$ increases, the central
contact region shrinks continuously and eventually collapses at a critical
threshold, leaving only two point contacts, i.e.\ a strain-gradient
elasticity analogue of a dual Flamant-type configuration that still
produces bounded displacements and strains throughout.

From an energetic standpoint, the $J$-integral provides a natural
Eshelby-type measure of the tendency of the contact edge to advance or
recede. In the adhesive-like full-contact regime, $J$ remains finite and
decreases relative to its classical counterpart as the microstructural
length increases, reflecting an energetic strengthening of the interface.
In the partially separated configuration, enforcing $J = 0$ at the moving
contact front ($x = \pm b$) singles out the physically admissible pressure
field and directly links the onset of separation to an energetic criterion
within the same strain-gradient framework.

These mechanisms are inaccessible within classical elasticity, underscoring
the enriched descriptive power of strain-gradient elasticity for modelling
interfacial mechanics in microstructured and soft materials. In view of
future comparisons with high-resolution indentation experiments on
polymers, ceramics or biological tissues, the simplified strain-gradient
elasticity theory with a single material length scale should be regarded
as a first-step model: it captures qualitative size-dependent mechanisms
(tensile edge tractions, separation and edge-supported indentation), but
quantitative calibration for specific materials will likely require
identifying a more general multi-parameter strain-gradient law.

\begin{appendices}
\counterwithin{equation}{section}
\section{}
In this Appendix, we show the steps for the derivation of the final form of the governing integral equation \eqref{WIE1} for the contact problem where the whole contact region under the indenter remains flat. First, we note that
\begin{equation}
\label{fpΠ}
\int_{-a+\varepsilon}^{a-\varepsilon} \frac{d\Pi(t)}{dt} \, dt = \Pi(a-\varepsilon) - \Pi(-a+\varepsilon) = 2\Pi(a-\varepsilon),
\end{equation}
since $\Pi(t)$ is an odd function. Considering that in the bilateral (adhesive type) contact
\begin{equation}
\Pi (t) = O\left( (a^2 - t^2)^{-1/2} \right) \quad \text{as} \quad t \to \pm a,
\end{equation}  
we have  $\lim_{\varepsilon \to 0} \Pi (a-\varepsilon) = \infty$, and the integral in \eqref{fpΠ} does not exist in the classical sense. However, following Junghanns et al. \cite{junghanns2010integral}, it is meaningful in the finite-part (f.p.) sense, and we may write:
\begin{equation}
\label{fpInt}
f.p. \int_{-a}^{a} \frac{d\Pi(t)}{dt} \, dt = 0.
\end{equation}
Here, it is important to note that this vanishing of the finite-part integral is assumed without loss of generality. Indeed, since the pressure is defined as
\begin{equation}
p(t) = \frac{d\Pi(t)}{dt} + C,
\end{equation}
and the total force is given by
\begin{equation}
\int_{-a}^{a} p(t) \, dt =P \quad \Rightarrow \quad  f.p. \int_{-a}^{a} \frac{d\Pi(t)}{dt} dt + 2a C=P \quad \Rightarrow \quad C=\frac{P}{2a} \, ,
\end{equation}
any non-zero value of the finite-part integral in \eqref{fpInt} would be absorbed into a redefinition of the constant $C$ to match the imposed total force. Therefore, setting it to zero serves as a convenient normalization of the primitive function $\Pi(t)$, and does not restrict generality. This further enables us, by combining Eqs \eqref{Comple} and  \eqref{Prim} to write that: 
\begin{equation}
\int_{-a}^{a} \Pi(t) \frac{dK(x-t)}{dt} \, dt = \lim_{\varepsilon \to 0} 
\left\{ \Big[ \Pi(t) K(x-t) \Big]_{-a+\varepsilon}^{a-\varepsilon} 
- \int_{-a+\varepsilon}^{a-\varepsilon} \frac{d\Pi(t)}{dt} K(x-t) \, dt \right\},
\end{equation}
which by taking into account \eqref{fpInt} and the asymptotic behavior of $\Pi(t)$ the above limit exists and can be written as
\begin{equation}
\label{HypertoLog}
\int_{-a}^{a} \Pi(t) \frac{dK(x-t)}{dt} \, dt = - f.p. \int_{-a}^{a} \frac{d\Pi(t)}{dt} K(x-t) \, dt.
\end{equation}
The  integral on the RHS of \eqref{HypertoLog} is taken in the finite-part sense due to the hypersingular behavior of $d\Pi /dt$. Utilizing \eqref{Prim}  and the above results, the integral equation \eqref{HIE0} can now be written as
\begin{equation}
\label{dKernIe}
\int_{-a}^{a} \Pi(t) \frac{dK(x-t)}{dt} \, dt - \frac{P}{2a} \int_{-a}^{a} K(x-t) \, dt = 0,
\end{equation}
for the unknown function $\Pi(t)$. Next, from Eq. \eqref{Kern}, we have that
\begin{equation}
\label{dKern}
\frac{dK\left( x-t \right)}{dt} = \frac{d}{dt} \int_{0}^{\infty} \xi A_{y}(\xi) \sin \left( \xi (x-t) \right) d\xi  
= -\int_{0}^{\infty} \xi^2 A_{y}(\xi) \cos \left( \xi (x-t) \right) d\xi.
\end{equation}
In order to make the kernel $dK/dt$ in \eqref{dKernIe} explicit and separate its singular and regular parts, we examine the asymptotic behavior of the function \(\xi^2 A_{y}(\xi)\) as \(\xi \to \infty\). By using theorems of the Abel-Tauber type \cite{Roo69} and noting that:
\begin{equation}
\lim_{\xi \to \infty} \xi^2 A_{y}(\xi) = \frac{(1-\nu)(7-4\nu)}{2(5-4\nu) \ell^2 \xi} = \frac{\kappa}{2 \ell^2 \xi},
\quad \text{with} \qquad
\kappa = \frac{(1-\nu)(7-4\nu)}{(5-4\nu)}.
\end{equation}
we finally derive that
\begin{equation}
\label{fpcos}
\begin{aligned}
    \lim_{x \to t} \frac{dK(x-t)}{dt} &= \lim_{\xi \to \infty} \int_{0}^{\infty} 
    \left[ -\xi^2 A_{y}(\xi) \right] \cos \left( \xi (x-t) \right) d\xi \\
    &= -\frac{\kappa}{2\ell^2} (f.p.) \int_{0}^{\infty} \frac{1}{\xi} \cos \left( \xi (x-t) \right) d\xi
    = \frac{\kappa}{2\ell^2} \ln \left| x-t \right|.
\end{aligned}
\end{equation}
where in the finite part evaluation of the last integral in \eqref{fpcos} we have omitted the Euler constant which apparently does not affect the final form of the integral equation due to \eqref{comple2}.

Accordingly, the integral equation \eqref{dKernIe} assumes its final form:
\begin{equation}
\frac{\kappa}{2\ell^2} \int_{-a}^{a} \Pi(t) \ln |x - t| \, dt 
+ \int_{-a}^{a} \Pi(t) N(x - t) \, dt 
= \frac{P}{2a} \int_{-a}^{a} K(x - t) dt, \quad |x| < a,
\end{equation}
where the regular kernel \( N(x - t) \) is defined as
\begin{equation}
\label{RegN}
N(x - t) = \frac{dK(x - t)}{dt} - \frac{\kappa}{2\ell^2} \ln |x - t|.
\end{equation}
The above integral equation is a first-kind weakly singular integral equation with respect to the unknown function \( \Pi(t) \).

\counterwithin{equation}{section}
\section{}
\subsection{Bilateral contact: Adhesive approach}
The solution of the integral equation \eqref{WIE1} is obtained using the Gauss-Chebyshev quadrature after appropriate normalization taking into account the presence of the logarithmic kernel and the asymptotic behaviour of $\Pi (t)$ at the edge of the contact region. Utilizing the dimensionless quantities: $\tilde{x}=x/a$, $\tilde{t}=t/a$, $\zeta =\xi \,a$, and $\ell =q\,a$, the integral equation, in view also of \eqref{comple2}, is normalized over the interval $\left[ -1,\,\,1 \right]$, as
\begin{equation}
\frac{\kappa}{2{{q}^{2}}}\int_{-1}^{1}{\tilde{\Pi }\left( {\tilde{t}} \right)\ln \left| \tilde{x}-\tilde{t} \right|\,d\tilde{t}}+\int_{-1}^{1}{\tilde{\Pi }\left( {\tilde{t}} \right)\tilde N\left( \tilde{x}-\tilde{t} \right)\,d\tilde{t}}=\frac{1}{2}\int_{-1}^{1}{\tilde K(\tilde{x}-\tilde{t})d\tilde{t}}
\end{equation}
where $\tilde{\Pi}(\tilde{t})=\Pi(t)/P$, $\tilde K(\tilde x-\tilde t)=aK(x-t)$ and $\tilde N(\tilde x- \tilde t)=a^2N(x-t)$. We note that, after normalisation with respect to the half-width $a$ and the applied load $P$,
the shape of the solution depends only on the microstructural ratio $\ell/a$ and on Poisson’s
ratio $\nu$; the shear modulus $\mu$ enters only as an overall scale factor in the traction 
and displacement fields. All pressures are therefore plotted in the dimensionless form $ap/P$ 
and displacements in the form $\mu u/P$ in the figures of Section~4.

The normalized density $\tilde{\Pi }$ is written as 
\begin{equation}
\label{repΠ}
\tilde{\Pi }(\tilde{t}) = \sum\limits_{n=0}^{N} d_n T_n(\tilde{t}) (1 - \tilde{t}^2)^{-1/2},
\end{equation}
where \( T_n(\tilde{t}) \) are the Chebyshev polynomials of the first kind, and $d_n$ are unknown parameters (constants). From the complementary condition \eqref{comple2}, it can be readily shown that $d_0 = 0$ in \eqref{repΠ}. Moreover, using the well-known result for $\abs{\tilde{x}}<1$ \cite{chrysakis1992numerical}
\begin{equation}
\int_{-1}^{1} T_n(\tilde{t}) (1 - \tilde{t}^2)^{-1/2} \ln |\tilde{x} - \tilde{t}| \, d\tilde{t} 
= -\frac{\pi}{n} T_n(\tilde{x}), \quad n \geq 1,
\end{equation}
the integral equation assumes the functional form for $ \abs{\tilde x} \le 1$
\begin{equation}
\label{AdIE}
-\frac{\pi  \kappa}{2 q^2} \sum\limits_{n=1}^{N} d_n \frac{T_n(\tilde{x})}{n} 
+ \sum\limits_{n=1}^{N} d_n \mathcal{H}_n (\tilde{x}) 
= M(\tilde{x}) ,
\end{equation}
with
\begin{equation}
\label{regInts}
\mathcal{H}_{n}(\tilde{x}) = \int_{-1}^{1} \frac{T_n(\tilde{t})}{\sqrt{1 - \tilde{t}^2}} \tilde N(\tilde{x} - \tilde{t}) \, d\tilde{t} \, , \qquad \text{and} \qquad M(\tilde{x}) = \frac{1}{2} \int_{-1}^{1} \tilde K(\tilde{x} - \tilde{t}) \, d\tilde{t}.
\end{equation}
The numerical integration of the regular integrals in \eqref{regInts} poses no difficulty and can be performed using standard Gauss quadrature integration techniques. The system of algebraic equations \eqref{AdIE} is solved numerically by using an appropriate collocation technique, where the collocation points are chosen as the roots of the second kind Chebyshev polynomial \( U_N(\tilde{x}) \), viz. 
$
\tilde{x}_j = \cos\left(\frac{j\pi}{N+1}\right)$, $j = 1, 2, \dots, N.
$
Solution convergence was accomplished for different numbers of collocation points depending on the ratio $\ell/a$. After calculating the parameters $d_n$ ($n = 1, \dots, N$), the density $\Pi(t)$ can be evaluated using \eqref{repΠ} and accordingly the pressure from \eqref{Prim}. In particular, we have that
\begin{equation}
\tilde{p}(\tilde{t}) = \frac{d\tilde{\Pi}(\tilde{t})}{d\tilde{t}} + \frac{1}{2} = \frac{1}{2} + \frac{\tilde{t}}{\left( 1 - \tilde{t}^2 \right)^{3/2}} \sum_{n=1}^{N} d_n T_n(\tilde{t}) + \frac{1}{\sqrt{1 - \tilde{t}^2}} \sum_{n=1}^{N} n d_n U_{n-1}(\tilde{t}),
\end{equation}
where $\tilde{p}(\tilde{t}) = p(t)a/P$. Now, as $\tilde{t} \to \pm 1$, we have that
\begin{equation}
\mathcal{K_I} = \lim_{\tilde{t} \to \mp 1} \tilde{p}(\tilde{t}) (1 \pm \tilde{t})^{3/2} = 2^{-3/2} \sum_{n=1}^{N} (\mp 1)^{n+1}d_n,
\end{equation}
where $\mathcal{K_I} \equiv \mathcal{K_I}\left(\ell/a, \nu \right)$ is analogous to a (dimensionless) stress intensity factor. Note that $\mathcal{K_I}$ is negative since the stresses are tensile at the edges of the contact region.
On the other hand, using the asymptotic result \eqref{asymptP}, we have:
\begin{equation}
\lim_{\tilde{t} \to \mp 1} \tilde{p}(\tilde{t}) (1 \pm \tilde{t})^{3/2} = -\frac{8 \mu a^{3/2} (5 - 4\nu)}{P (11 - 16\nu)} \left( \frac{\ell}{a} \right)^2 A.
\end{equation}
Equating the two expressions:
\begin{equation}
A = -\frac{P (11 - 16\nu)}{8 \mu a^{3/2} (5 - 4\nu)} \left( \frac{a}{\ell} \right)^2 \mathcal{K_I}.
\end{equation}
This relation shows explicitly that the amplitude $A$ of the inner
asymptotic field is fixed by matching the
near-edge expansion to the full-field analytical solution through the factor $\mathcal{K_I}$. In other words, the local
strain-gradient asymptotics parametrised by $A$ are fully determined
only after they are coupled to the global solution via $\mathcal{K_I}$.

\subsection{Unilateral contact: Partial separation}
The solution of the integral equation \eqref{SepIE1}, corresponding to the partially
separated contact configuration, is obtained with the same Chebyshev-based collocation
scheme as in the adhesive case (Appendix~B.1). In the separation setting all quantities are
normalized with respect to the half-width $b$ of the central contact zone:
$\tilde{x}=x/b$, $\tilde{t}=t/b$, $\zeta = \xi\,b$, and $\ell = q\,b$. In this case,
Eq.~\eqref{AdIE} still holds but with $M(\tilde{x})$ redefined as
\begin{equation}
M(\tilde{x})=\frac{Q}{P} \left[ \tilde{K}(\tilde{x}+a_0)+\tilde{K}(\tilde{x}-a_0)\right]
+\left(\frac{1}{2}-\frac{Q}{P}\right) \int_{-1}^{1}\tilde{K}(\tilde{x}-\tilde{t})\,d\tilde{t},
\end{equation}
where $a_0=a/b$.

Unlike the bilateral contact case, the separation problem introduces two additional unknowns:
the half-contact length $b$ and the magnitude of the concentrated edge force $Q$. The
normalized kernel $\tilde{K}$ depends on the ratio $\ell/b$, so that for each trial value
of $b/a$ the collocation system is assembled using the corresponding value of $\ell/b$, and
the unknown coefficients $d_n$ are evaluated from the solution in terms of $Q/P$ (with $P$
the total applied load). The endpoint regularity condition \eqref{limitcond} is tantamount,
in the discrete setting, to the constraint $\sum_{n=1}^{N} d_n = 0$, which provides the
additional equation needed to determine $Q/P$ for each trial value of $b/a$.
The subsequent update of $b/a$ is based on the compatibility condition
$u_y(0) = u_y(a)$ (equivalently $u_y(0) = u_y(a_0)$ in the normalised coordinate
$\tilde{x}=x/b$) and on the residual: $
\mathcal{R}^{(k)} = u_y^{(k)}(0) - u_y^{(k)}(\pm a)$, as described in the main text (see Table~\ref{tab:iterative}); this shooting-type strategy
yields a well-posed iterative scheme for the unique determination of both the contact
extent and the edge reactions in the partially separated regime.

\end{appendices}

\addcontentsline{toc}{section}{References}

\bibliographystyle{unsrt}
\bibliography{Bibliography1}

\end{document}